\documentclass[aps,prd,10pt,a4paper,nofootinbib,groupedaddress]{revtex4-2}
\usepackage{amsmath,amssymb,graphicx,bm,xcolor}
\usepackage[colorlinks=true,linkcolor=blue!50!black,citecolor=blue!50!black,urlcolor=blue!50!black]{hyperref}
\usepackage{orcidlink}
\newcommand{\Mpl}{M_{\rm Pl}}
\newcommand{\zrel}{z_{\rm rel}}
\begin{document}

\title{Dark-matter-triggered AdS-to-dS transitions in interacting phantom cosmology}

\author{Anirban Chatterjee\,\orcidlink{0000-0002-8904-7133}}
\email[]{anirban.chatterjee@gm.rkmvu.ac.in}
\email[Alternative email: ]{iitkanirbanc@gmail.com}
\affiliation{Department of Physics, School of Mathematical Sciences, Ramakrishna Mission Vivekananda Educational and Research Institute, Belur Math, Howrah 711202, West Bengal, India}

\date{\today}

 \begin{abstract}
Dark energy that switches from an anti--de Sitter-like to a de Sitter regime can be described by a phantom scalar field, but if Hubble friction alone holds the field, the switch epoch depends on its initial value. We show that a coupling to cold dark matter ties this epoch to the Lagrangian instead. The dark-matter mass is $m(\phi)=m_0[1+\beta\,b(\phi)]$, with $b$ a localized bump of width $\gamma$. Because a phantom climbs its effective potential, the dark-matter density creates a maximum that traps the field in the negative-energy phase. As matter dilutes, this maximum disappears in a saddle-node bifurcation and releases the field at $(1+\zrel)^3\propto\gamma\,V'/(\beta\rho_{c0})$, wherever it started within the trap basin. We fit two such models to Union3, DESI DR2 BAO, cosmic chronometers and Planck distance priors. With one extra parameter, they improve on $\Lambda$CDM by $\Delta\chi^2=-4.97$ and $-3.65$, and similarly with two other supernova samples; with two shape parameters free, information criteria no longer prefer them. The dark-energy density changes sign at $z_\dagger\simeq3.0$ and $2.6$, with $H_0=68.85\pm0.33$ and $69.15\pm0.31\,{\rm km\,s^{-1}Mpc^{-1}}$. The improvement comes from reconciling DESI with the CMB. The coupling also mediates a repulsive, transient force between dark-matter particles, while the modified background raises $\sigma_8$ by $3$--$4\%$.
\end{abstract}

\maketitle

\section{Introduction}\label{sec:intro}

A single positive constant in Einstein's equations is enough to explain why the expansion of the Universe has been accelerating for the last several billion years. Together with cold dark matter, it forms the $\Lambda$CDM model, whose six parameters reproduce the cosmic microwave background (CMB), the large-scale distribution of galaxies and the expansion history with remarkable accuracy~\cite{Planck:2018vyg}. Whether the dark energy has always behaved like a constant is much less certain, and two sets of measurements now press on exactly this point. The Hubble constant obtained with the Cepheid-calibrated distance ladder exceeds the value that $\Lambda$CDM infers from the CMB at about the $5\sigma$ level~\cite{Riess:2021jrx}. In parallel, the baryon acoustic oscillation (BAO) measurements of the second data release (DR2) of the Dark Energy Spectroscopic Instrument (DESI), combined with the CMB, favour an evolving dark energy over a cosmological constant at $3.1\sigma$, and at $2.8$--$4.2\sigma$ once supernovae are included, depending on the sample~\cite{DESI:2025zgx}. For the parametrization $w(a)=w_0+w_a(1-a)$ of the dark-energy equation of state, the preferred solutions have $w_0>-1$ and $w_a<0$: the equation of state was below $-1$ at earlier times. None of this identifies a mechanism. It does make it reasonable to ask whether the dark-energy density was constant, or even positive, throughout cosmic history.

A negative dark-energy density at high redshift is one answer that keeps returning. Joint analyses of low- and high-redshift data allow a negative cosmological constant accompanied by a dynamical component, and some data combinations prefer it~\cite{Visinelli:2019qqu}; model-independent reconstructions favour a negative or vanishing dark-energy density at $z\gtrsim1.5$~\cite{Akarsu:2026anp}. The most developed form of this idea is a transition of the dark energy from an anti--de Sitter-like (AdS-like) to a de Sitter-like (dS-like) regime. In the $\Lambda_s$CDM model, which grew out of graduated dark energy~\cite{Akarsu:2019hmw}, the cosmological constant changes sign from negative to positive at $z_\dagger\approx1.7$--$2$~\cite{Akarsu:2023mfb}. The switch raises $H_0$ while leaving the CMB acoustic scale intact, and a comprehensive analysis found that it eases the $H_0$, supernova-magnitude and $S_8$ tensions at the same time~\cite{Akarsu:2023mfb}. It also changes the growth of structure: the AdS-like phase reduces the cosmic friction and speeds up growth, while the larger positive $\Lambda$ that follows slows it down~\cite{Akarsu:2025ijk}.

What could make the vacuum energy change sign is a separate question, and several answers have been proposed. Casimir forces of bulk fields in a dark extra dimension can drive an AdS$\to$dS crossover of the vacuum energy~\cite{Anchordoqui:2023woo}. Smooth sign-switching models have been constructed and their perturbations studied~\cite{Bouhmadi-Lopez:2025spo}. A phantom scalar field realizes the transition within general relativity (Ph-$\Lambda_s$CDM)~\cite{Akarsu:2025gwi}, and the observational status of this and related realizations, including the high-redshift BAO and the regularity of reconstructed scalar fields, has since been examined~\cite{Akarsu:2025dmj,Akarsu:2026lva}. What sets the redshift of the transition is less clear. In phenomenological models it is a free parameter; for a scalar field it depends on what holds the field before the switch.

The simplest agent that can hold a scalar field is Hubble friction. While $H$ is large, the friction term $3H\dot\phi$ keeps the field almost frozen on the negative part of its potential, and the field starts to move once the expansion has slowed down. Friction, however, acts on the velocity of the field and not on its position. It singles out no value at which the field should sit, and it does not erase the memory of where the field started. The epoch of the switch then depends on the initial value, which is inherited from much earlier epochs and has no reason to be the one that puts the switch at $z\sim2$--$4$. We call this the Hubble-friction problem. It is not tied to a particular potential: it is shared by every scalar-field realization of the switch in which Hubble friction alone holds the field. A phantom scalar~\cite{Caldwell:1999ew} that climbs a hyperbolic-tangent step from an AdS-like to a dS-like plateau shows how large the effect is. Shifting its initial value by only $0.005\,\Mpl$ moves the redshift $z_t$ at which the potential crosses zero from $2.12$ to $1.28$ or to $3.33$ (Appendix~\ref{app:validation}). A scalar-field account of the switch therefore needs more than friction, and has to answer two questions: what held the field in the AdS-like phase for most of cosmic history, and what released it at $z\sim2$--$4$? A satisfactory answer should tie the epoch of the switch to a physical scale already present in the Universe, rather than to an initial value.

In this paper the answer to both is dark matter. We couple the phantom to cold dark matter (CDM) through a field-dependent particle mass, $m(\phi)=m_0[1+\beta\,b(\phi)]$. Dark-matter particles whose mass depends on a scalar field, often called variable-mass particles, have a long history~\cite{Damour:1990tw,Wetterich:1994bg,Anderson:1997un,Amendola:1999er,Farrar:2003uw}. Because the coupling sits in the action rather than in a phenomenological energy-transfer rate, the energy exchange, the fifth force and the perturbation equations all follow from a single Lagrangian. The field then feels the effective potential $V_{\rm eff}=V(\phi)+\rho_c(\phi)$. A phantom climbs its potential instead of rolling down it, so a bump in $m(\phi)$, weighted by the CDM density, produces a local \emph{maximum} of $V_{\rm eff}$ that holds the field as long as the density is high. This is the phantom counterpart of the density-dependent behaviour of symmetron fields~\cite{Hinterbichler:2010es} and of the adiabatic regime of coupled dark matter, in which the field follows a density-dependent minimum~\cite{Bean:2007ny}; the wrong-sign kinetic term simply exchanges the roles of minima and maxima. As matter dilutes, the maximum disappears in a saddle-node bifurcation and the field is released, at a redshift set by the coupling and by the slope of the potential. Until then, the trap erases the memory of the initial conditions of any field that starts within its basin. The same coupling also mediates a force between dark-matter particles, repulsive for a phantom mediator, so the mechanism leaves an imprint on the growth of structure as well.

Interactions in the dark sector have a large literature. The work closest to ours is that of Leon and Saridakis, who coupled phantom dark energy to varying-mass dark-matter particles, with exponential and power-law potentials and mass functions, and showed that such couplings cannot alleviate the coincidence problem~\cite{Leon:2009dt}. More recently, an interacting-vacuum model with a general linear coupling was shown to let the dark-energy density evolve from negative to positive values, an interaction-driven AdS-to-dS transition, and was constrained with DES-Dovekie, DESI and CMB data~\cite{Zhao:2026dai}. Interacting phantom--dark-matter systems have also been analysed as dynamical systems~\cite{Paliathanasis:2024jxo}, couplings to matter can make quintessence appear phantom~\cite{Das:2005yj}, and sign switches of the dark-energy density have been obtained from interacting fluids~\cite{Ong:2022wrs} and from a matter--gravity coupling~\cite{Chakrabarty:2026ept}. The framework used here builds on variational formulations of algebraic and derivative scalar--fluid couplings~\cite{Pourtsidou:2013nha,Chatterjee:2021ijw,Bhattacharya:2022wzu}. Couplings of this kind have been applied to $k$-essence dark energy interacting with dark matter, including diffusive interactions, scaling solutions and ghost condensates~\cite{Bandyopadhyay:2017igc,Bandyopadhyay:2018zlz,Bandyopadhyay:2019ukl,Bandyopadhyay:2019vdd,Chatterjee:2020sit,Chatterjee:2021hhj,Chatterjee:2022uyw,Hussain:2022osn}, to curvature--matter couplings and viable $f(R)$ models~\cite{Jana:2023djt,Hussain:2023kwk,Ravi:2023nsn,Chatterjee:2023xli,Chatterjee:2023ais,Chatterjee:2023oqo,Chatterjee:2024rbh,Chatterjee:2024sjm}, and to the growth of structure~\cite{Chatterjee:2024duy,Chatterjee:2025htd}. Other late-time descriptions of the dark sector, such as dark-energy equation-of-state parametrizations and dark-matter particle creation, have been analysed dynamically and confronted with data~\cite{Chatterjee:2026sde,Chatterjee:2026ljl}, including the behaviour of metric perturbations when particles are produced~\cite{Bhattacharya:2020bwz}.

Three features set the present construction apart. The coupling is a localized bump in the dark-matter mass, not a monotonic mass function or a phenomenological energy-transfer rate. The transition is the release of the field from a density-supported maximum of the effective potential, so its epoch is fixed by the parameters of the action. And the dark energy is a phantom scalar with an action, from which the fifth force and the perturbations follow. As far as we know, a matter-triggered release of a phantom from an AdS-like phase has not been considered before. We build two models with different potentials and coupling profiles: a localized Gaussian well with a Gaussian mass bump (Model I), and a pole-type algebraic step with a Lorentzian mass bump (Model II). Both are held to the same list of requirements: consistency at the level of the action, a bounded potential with an AdS-like region and a dS end state, genuine trapping, the correct ordering of release and sign switches, a regular expansion history up to the present, insensitivity to initial conditions, healthy sound speeds, and a de Sitter future. We then confront both models with Union3 supernovae~\cite{Rubin:2023jdq}, DESI DR2 BAO~\cite{DESI:2025zgx}, cosmic chronometers and the Planck 2018 distance priors~\cite{Planck:2018vyg,Chen:2018dbv}, and follow the growth of structure both in the quasi-static limit and with the full linear equations.

The trap and its release can be described analytically from the action (Sec.~\ref{sec:action}). The trap strength is $m_{\rm eff}^2/H^2\simeq3c_b\beta\,\Omega_{c0}/(\gamma^2\Omega_m)$, and the release redshift obeys $(1+\zrel)^3\simeq\Omega_V'/(\beta\,\Omega_{c0}\max|b'|)$, which agrees with the numerical solutions to $0.3\%$. As a consequence, the transition no longer depends on where the field starts, provided it starts within the trap basin. For fields set at $z=10^6$, before the trap forms, anywhere in a window of width $\simeq0.035\,\Mpl$ around the bump, $z_t$ changes by less than $0.03$, whereas in the uncoupled models it moves by $2$--$4$ over the same window; outside the basin the field is not captured (Sec.~\ref{sec:dynamics}). Against the data, both models do better than $\Lambda$CDM, by $\Delta\chi^2=-4.97$ and $-3.65$ for one extra parameter, with every supernova sample we tried. When two shape parameters of each model are also left free,  the fit survives, but Akaike information criterion (AIC) no longer prefers the models and Bayesian information criterion (BIC) disfavours them (Sec.~\ref{sec:discussion}). The data place the zero of the potential early, at $z_t\simeq3.0$--$3.6$, and that of the scalar energy density at $z_\dagger\simeq2.6$--$3.1$, and give $H_0=68.85\pm0.33$ and $69.15\pm0.31\,{\rm km\,s^{-1}Mpc^{-1}}$. The improvement therefore comes from fitting DESI and the CMB together, not from moving $H_0$ towards its local value (Sec.~\ref{sec:data}).

In the growth of structure, the phantom-mediated force is repulsive and short-lived, and changes $\sigma_8$ by less than $0.4\%$. The modified background has the larger effect: it raises $\sigma_8$ by $3$--$4\%$ relative to $\Lambda$CDM fitted to the same data, so the models do not ease the $S_8$ tension. The full linear perturbations confirm the quasi-static growth to $0.3\%$ and change the Sachs--Wolfe (SW) plus late integrated Sachs--Wolfe (ISW) temperature power at $\ell\le30$ by less than $1\%$ (Sec.~\ref{sec:growth} and Appendix~\ref{app:pert}); a full CMB fit, including the acoustic peaks and polarization, is beyond the scope of this work. A dynamical-systems analysis finds no AdS fixed point. The trapped phase is a stable focus of the field subsystem that the solution follows adiabatically, the release is the fold at which this branch ends, and the dS point attracts the physical trajectories (Appendix~\ref{app:dsa}). The construction also has limitations, which we discuss where they arise: the scalar is a ghost, so the model can at best be an effective theory below a low cutoff, and the approach to de Sitter involves a mild super-acceleration (Secs.~\ref{sec:dynamics} and~\ref{sec:stability}).

The paper is organized as follows. Section~\ref{sec:action} presents the action, the field equations and the conditions for trapping and release. Section~\ref{sec:models} defines the two models, and Sec.~\ref{sec:dynamics} follows their dynamics and checks them against the requirements. Section~\ref{sec:data} describes the data and the fits, and Sec.~\ref{sec:growth} the growth of structure. Section~\ref{sec:discussion} discusses the results, Sec.~\ref{sec:stability} addresses stability and limitations, and Sec.~\ref{sec:conclusions} concludes.  Four appendices describe the Hubble-friction problem and validate our code (Appendix~\ref{app:validation}), record which simpler constructions fail and why (Appendix~\ref{app:design}), present the dynamical-systems analysis (Appendix~\ref{app:dsa}) and give the full linear perturbations (Appendix~\ref{app:pert}).
 
\section{Action and field equations}\label{sec:action}

We consider
\begin{align}
S=&\int d^4x\sqrt{-g}\left[\frac{R}{2\kappa^2}-X-V(\phi)\right]\nonumber\\
&-\int d^4x\sqrt{-g}\;m(\phi)\,n\;+\;S_{\rm constr}+S_b+S_r,\label{eq:action}
\end{align}
with $\kappa^2=8\pi G=\Mpl^{-2}$, signature $(-,+,+,+)$ and $X=-\tfrac12 g^{\mu\nu}\partial_\mu\phi\,\partial_\nu\phi$. The sign of the kinetic term is that of a phantom. The CDM is a pressureless fluid of number density $n$ whose number current is conserved; $S_{\rm constr}$ denotes the Lagrange-multiplier terms of the fluid action. Baryons, massive neutrinos ($S_b$) and radiation ($S_r$) are minimally coupled, so they feel no fifth force. We write
\begin{equation}
m(\phi)=m_0\,[1+\beta\,b(u)],\qquad u\equiv\phi/\Mpl,\label{eq:mass}
\end{equation}
where $b(u)$ is a bounded bump with maximum $b(u_*)=1$ at its centre $u_*$ and $b\to0$ far from it, and $\beta>0$.

Varying the action gives a dust stress tensor $T_c^{\mu\nu}=m(\phi)\,n\,U^\mu U^\nu$ with $\nabla_\mu(nU^\mu)=0$, the scalar stress tensor with $\rho_\phi=-X+V$ and $p_\phi=-X-V$, and
\begin{equation}
\Box\phi+V_{,\phi}+n\,m_{,\phi}=0.\label{eq:kg}
\end{equation}
In a flat FLRW background,
\begin{align}
&\ddot\phi+3H\dot\phi=\frac{\partial V_{\rm eff}}{\partial\phi},\qquad V_{\rm eff}(\phi;n)\equiv V(\phi)+m(\phi)\,n,\label{eq:kgfrw}\\
&\dot\rho_c+3H\rho_c=\frac{m_{,\phi}}{m}\,\dot\phi\,\rho_c,\qquad \rho_c=m(\phi)\,n.\label{eq:exchange}
\end{align}
The energy exchange~\eqref{eq:exchange} is a consequence of the action, not an input; it has the familiar form of coupled-quintessence models~\cite{Amendola:1999er}, and any rate of the form $Q\propto\rho_c\dot\phi\,G(\phi)$ follows from Eq.~\eqref{eq:action} with $m\propto\exp\int G\,d\phi$. Since the coupling is linear in $n$, the CDM pressure vanishes identically and the CDM sound speed is zero;  the nonlinear couplings that we tested give $c_s^2<0$ in some range of density (Appendix~\ref{app:design}). The scalar has $c_s^2=1$. We denote the equation of state of the scalar by $w_\phi\equiv p_\phi/\rho_\phi$ and that of the total cosmic fluid by $w_{\rm eff}\equiv p_{\rm tot}/\rho_{\rm tot}=-1-2\dot H/(3H^2)$.

\paragraph{Trapping and release:} Equation~\eqref{eq:kgfrw} shows that the phantom is pushed towards larger $V_{\rm eff}$. A stationary configuration at fixed $n$ requires $\partial_\phi V_{\rm eff}=0$ and is restoring when $\partial^2_\phi V_{\rm eff}<0$, i.e.\ at a local \emph{maximum} of $V_{\rm eff}$. We define
\begin{equation}
m_{\rm eff}^2\equiv-\partial^2_\phi V_{\rm eff}\big|_{\phi(t)} .\label{eq:meff}
\end{equation}
The field is trapped if $m_{\rm eff}^2\gg H^2$, so that it follows the density-dependent maximum adiabatically; Hubble friction alone would merely freeze it. When the CDM density falls below a critical value the maximum merges with the neighbouring minimum, $\partial_\phi V_{\rm eff}=\partial_\phi^2V_{\rm eff}=0$, and the field is released. This saddle-node defines $\zrel$.

\paragraph{Dimensionless system:} With $N=\ln a$, $s=a^{-3}$, $v=du/dN$, $E=H/H_0$, densities in units of $3H_0^2\Mpl^2$ and $\Omega_V(u)=V/(3H_0^2\Mpl^2)$,
\begin{align}
E^2\Big(1+\frac{v^2}{6}\Big)&=\mathcal{M}+\Omega_r s^{4/3}+\Omega_V(u),\label{eq:friedmann}\\
\ell\equiv\frac{E'}{E}&=\frac{v^2}{2}-\frac{3\big(\mathcal{M}+\frac43\Omega_rs^{4/3}\big)}{2E^2},\\
v'&=-(3+\ell)\,v+\frac{3}{E^2}\big[\Omega_V'(u)+\Omega_{c0}\,s\,\beta\,b'(u)\big],\label{eq:vprime}
\end{align}
where $\mathcal{M}\equiv(\Omega_b+\Omega_\nu)s+\Omega_{c0}s\,[1+\beta b(u)]$ is the total matter density (baryons, one massive neutrino species and CDM). Primes on $v$ and $E$ denote derivatives with respect to $N$, those on $\Omega_V$ and $b$ derivatives with respect to $u$. Here $\Omega_{c0}$ is the bare CDM density ($m=m_0$) today. Physical densities are written as $\omega_i\equiv\Omega_ih^2$ with $H_0=100h\,{\rm km\,s^{-1}Mpc^{-1}}$: $\omega_b\equiv\Omega_bh^2$ for baryons, $\omega_\nu\equiv\Omega_\nu h^2$ for neutrinos, and $\omega_c\equiv\Omega_{c0}\,[1+\beta b]\,h^2$ for CDM, with $b$ evaluated at the trap point. We have verified symbolically, for arbitrary $V$ and $b$, that the total energy is conserved on shell and that the constraint~\eqref{eq:friedmann} is an exact first integral of Eqs.~(\ref{eq:vprime}) and $E'=\ell E$.

Near the trap the bump dominates the curvature of $V_{\rm eff}$, and in the matter era
\begin{equation}
\frac{m_{\rm eff}^2}{H^2}\simeq\frac{3\,c_b\,\beta\,\Omega_{c0}}{\gamma^2\,\Omega_m},\label{eq:trapstrength}
\end{equation}
with $\gamma$ the width of the bump, $c_b=1$ (Gaussian) or $2$ (Lorentzian), and $\Omega_m$ the total matter density parameter. The ratio is constant in the matter era. Genuine trapping therefore requires $\beta\gg \gamma^2\Omega_m/(3c_b\Omega_{c0})$. Release happens when the largest restoring force of the bump, $\Omega_{c0}s\beta\max|b'|$, falls below the slope of the potential there; to leading order, with $\Omega_V'$ taken constant across the bump,
\begin{equation}
(1+\zrel)^3\simeq\frac{\Omega_V'(u_{\rm sn})}{\beta\,\Omega_{c0}\max|b'|},\label{eq:zrel}
\end{equation}
with $\max|b'|=e^{-1/2}/\gamma$ at $u_{\rm sn}=u_*+\gamma$ for a Gaussian, and $3\sqrt3/(8\gamma)$ at $u_{\rm sn}=u_*+\gamma/\sqrt3$ for a Lorentzian. The release epoch is thus fixed by the parameters of the action. 

\section{Two models: a Gaussian well and a pole-type step}\label{sec:models}

We parametrize the potential by its dS level $\Omega_\Lambda$, fixed by $E(0)=1$, and by $\delta$, the ratio of the AdS-like level to the dS level of the bare potential, so that $\delta<0$ means a negative level. The value $\delta=-1$ is the mirror case of $\Lambda_s$CDM and $\delta\to1$ recovers $\Lambda$CDM. Table~\ref{tab:models} summarizes the two models.

\emph{Model I} (localized AdS well, Gaussian mass bump):
\begin{equation}
\Omega_V=\Omega_\Lambda\big[1-(1-\delta)\,e^{-u^2/2\sigma^2}\big],\qquad b=e^{-(u-u_*)^2/2\gamma^2}.\label{eq:model1}
\end{equation}
The potential has dS plateaus on both sides of a negative well, whose bottom is at $\Omega_V(0)=\delta\,\Omega_\Lambda$. Centring the bump at $u_*\neq0$ breaks the reflection symmetry $u\to-u$: the field is held on one flank of the well and, once released, climbs out in a definite direction. A symmetric coupling would leave the escape direction to fluctuations, and so produce domain walls, and would make the escape time depend on the initial displacement (Appendix~\ref{app:design}).

\emph{Model II} (pole-type algebraic step, Lorentzian mass bump):
\begin{align}
\Omega_V&=\Omega_\Lambda\Big[\frac{1+\delta}{2}+\frac{1-\delta}{2}\,\frac{x}{\sqrt{1+x^2}}\Big],\qquad x=\lambda u,\nonumber\\
b&=\frac{1}{1+(u-u_*)^2/\gamma^2}.\label{eq:model2}
\end{align}
The potential steps from the AdS-like plateau $\delta\,\Omega_\Lambda$ at $x\to-\infty$ to the dS plateau $\Omega_\Lambda$ at $x\to+\infty$. The step approaches its plateaus as a power law, as in pole-type plateau potentials, rather than exponentially as for $\tanh$; the long-tailed coupling decays as $(u-u_*)^{-2}$.

Both potentials are bounded from above, so the phantom cannot run to a Big Rip~\cite{Caldwell:1999ew}, and both have a positive plateau as their end state.  In both models $\beta\to0$ removes the trap; the field is then held by Hubble friction alone, and the Hubble-friction problem returns (Appendix~\ref{app:validation}). The shapes ($\sigma,u_*,\gamma$ and $\lambda,u_*,\gamma$) are fixed in this work (Table~\ref{tab:models}). They were chosen after a scan in which wider bumps and wells either reduced to the $\Lambda$CDM limit or were driven by the data to the untrapped corner $\beta\to0$; this is discussed in Sec.~\ref{sec:discussion} and Appendix~\ref{app:design}.

\begin{table}[t]
\caption{The two models. $\Omega_V$ is the potential in units of $3H_0^2\Mpl^2$; $\delta$ is the AdS-like level of the bare potential relative to its dS level ($\delta=-1$ in the fits); $H_0=100h\,{\rm km\,s^{-1}Mpc^{-1}}$. The last row is the potential at the bump centre, close to where the field is held, in units of the dS level $V_{\rm dS}$ of the plateau.}\label{tab:models}
\begin{ruledtabular}
\begin{tabular}{lcc}
 & Model I & Model II\\\hline
potential & Gaussian AdS well & pole-type step\\
mass bump $b(u)$ & Gaussian & Lorentzian\\
fixed shape & $\sigma=0.05$, $u_*=0.02$ & $\lambda=20$, $\lambda u_*=-1$\\
 & $\gamma=0.005$ & $\gamma=0.005$\\
free parameters & $\omega_b,\omega_c,H_0,\beta$ & $\omega_b,\omega_c,H_0,\beta$\\
set by conditions & \multicolumn{2}{c}{$\Omega_\Lambda$ from $E(0)=1$; field starts at the trap point, $v=0$}\\
$V(u_*)/V_{\rm dS}$ & $-0.846$ & $-0.707$
\end{tabular}
\end{ruledtabular}
\end{table}

\section{Background dynamics: trapping, release and initial conditions}\label{sec:dynamics}

We integrate Eqs.~\eqref{eq:friedmann}--\eqref{eq:vprime} forward from $z=3000$ with an eighth-order Runge--Kutta method (relative tolerance $10^{-8}$ to $10^{-9}$). The field starts at the trap point, the local maximum of $V_{\rm eff}$ nearest to $u_*$, with $v=0$, and $\Omega_\Lambda$ is found by shooting for $E(0)=1$. The parameter $\omega_c$ is the physical CDM density of the trapped phase, scaled to today, which is the quantity the CMB sees. Radiation follows $\Omega_r=\Omega_m/(1+z_{\rm eq})$ with $z_{\rm eq}=2.5\times10^4\,\Omega_mh^2\,(T_{\rm CMB}/2.7\,{\rm K})^{-4}$~\cite{Chen:2018dbv}, and one massive neutrino of mass $0.06$~eV ($\omega_\nu=0.00064$) is counted as matter. Our code reproduces all 14 entries of Table~I of Ref.~\cite{Akarsu:2025gwi} (Appendix~\ref{app:validation}).

Every model is required to satisfy the following conditions: action-level consistency, (G0) (Sec.~\ref{sec:action}); a potential bounded from above, with a negative region and a dS plateau, (G1); genuine trapping, $m_{\rm eff}^2/H^2>10$ at the field for $\zrel+0.5<z<1000$, (G2); the chronology $\zrel\ge z_t>z_\dagger$, where $V=0$ at $z_t$ and $\rho_\phi=0$ at $z_\dagger$, together with acceleration today, (G3); $E^2>0$ and $\dot H<0$ (no super-acceleration, $w_{\rm eff}>-1$) from the start of the integration to the present, and $\Omega_m+\Omega_r>0.99$ at $z=20$, (G4); insensitivity to initial conditions, (G5), meaning that with the field set at $z=10^6$, before the trap forms, $z_t$ changes by less than $0.05$ for initial fields $|u_{\rm in}-u_*|\le2\gamma$ and for all initial velocities allowed by nucleosynthesis, $|v_{\rm in}|\le5\times10^{-4}$; $c_s^2=0$ for CDM and $1$ for the scalar, (G6); and a de Sitter future, $\Omega_\phi\to1$ and $\dot H/H^2\to0$, with no Big Rip, (G7). The velocity bound in (G5) follows from nucleosynthesis: in the radiation era $v\propto a^{-1}$, so a phantom kinetic fraction below $1\%$ at $z\sim4\times10^8$ implies $|v|\lesssim6\times10^{-4}$ at $z=10^6$.

\begin{figure}[t]
\includegraphics[width=0.85\textwidth]{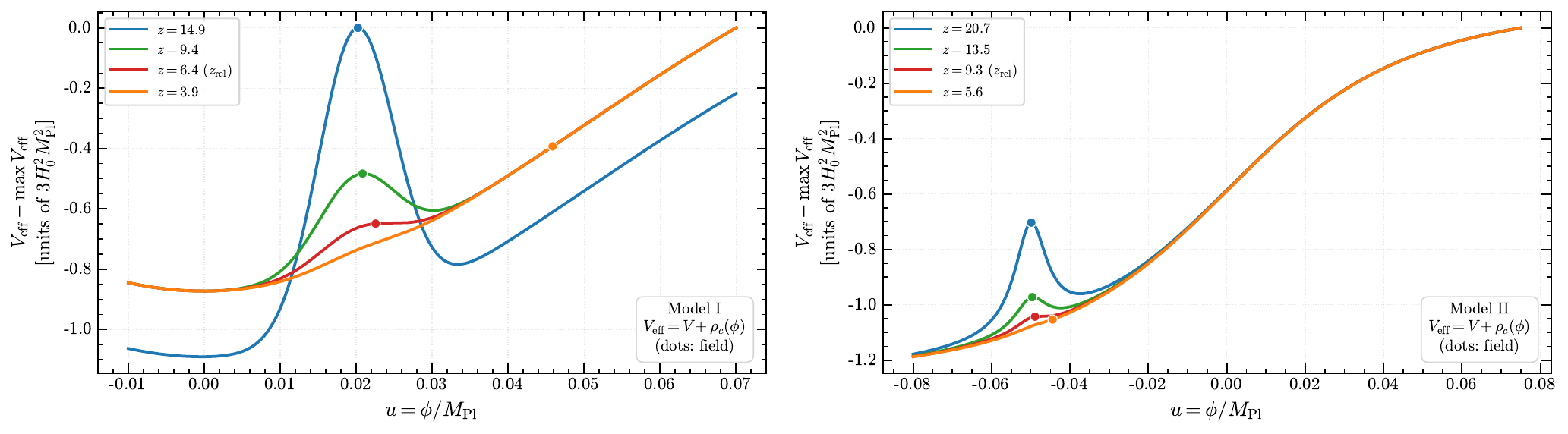}
\caption{Effective potential $V_{\rm eff}=V+\rho_c(\phi)$ at four redshifts for the best fits ($\delta=-1$), shifted so that its maximum is zero; dots mark the field. At high density the CDM term makes a local maximum that holds the phantom; at $\zrel$ (red) it merges with the neighbouring minimum, and afterwards the field climbs towards the dS plateau.}\label{fig:veff}
\end{figure}

Figure~\ref{fig:veff} shows how the trap works at the best-fit parameters of Sec.~\ref{sec:data}. The trap is strong: before release, the minimum of $m_{\rm eff}^2/H^2$ along the solution is $67$ (Model I) and $23$ (Model II). These values lie below the matter-era estimate~\eqref{eq:trapstrength}, $97$ and $30$, because radiation still contributes at $z\sim10^3$. The release redshifts from Eq.~\eqref{eq:zrel}, $\zrel=6.45$ and $9.34$, agree with the numerical saddle-node, $6.44$ and $9.33$. After release the field climbs and crosses $V=0$ at $z_t=3.59$ (I) and $3.25$ (II); its energy density crosses zero later, at $z_\dagger=3.06$ and $2.77$, as in the uncoupled model~\cite{Akarsu:2025gwi}. The equation of state $w_\phi$ diverges at that crossing, harmlessly, while $\rho_\phi$ and $p_\phi$ stay finite.

\begin{figure}[t]
\includegraphics[width=0.9\textwidth]{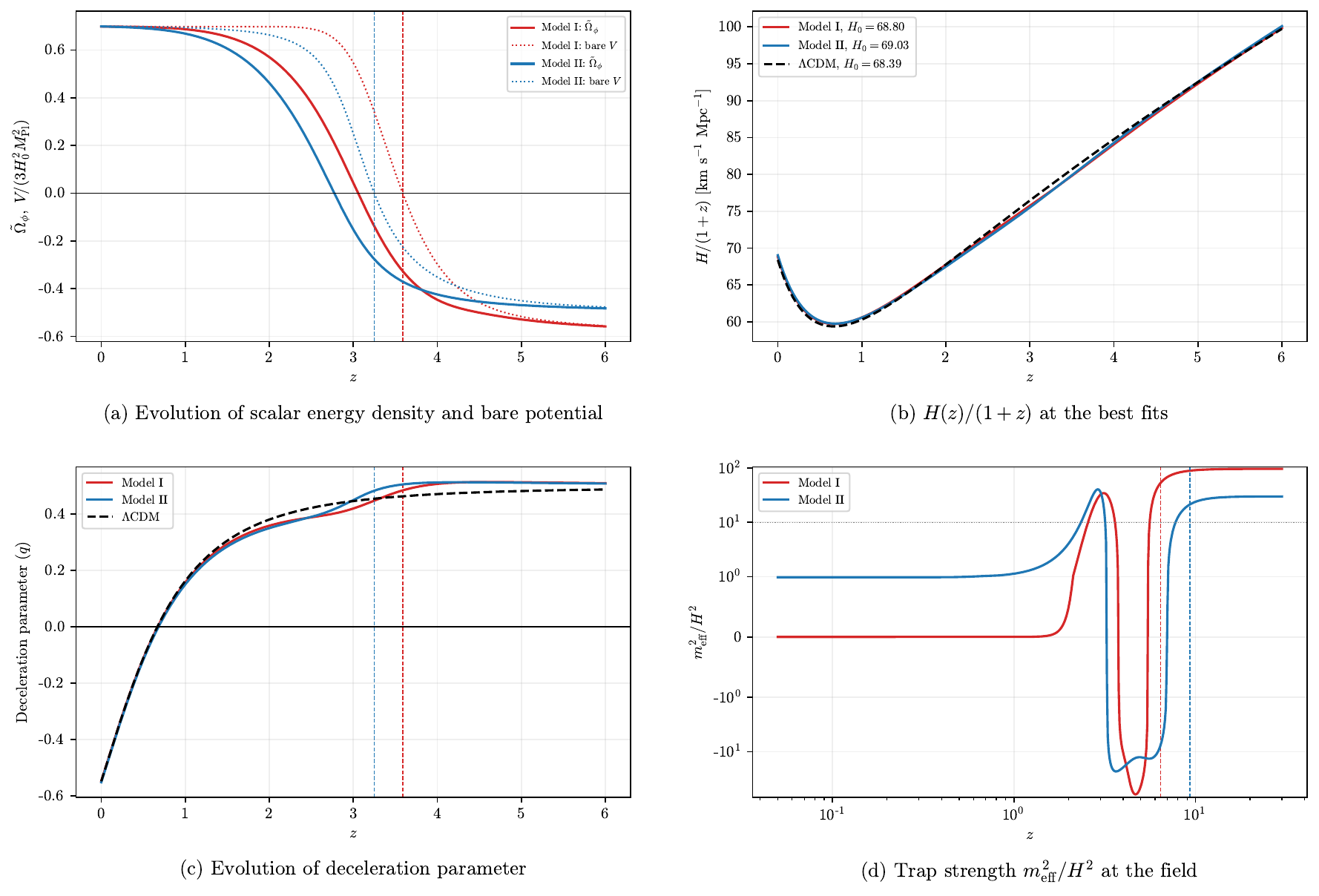}
\caption{Best-fit histories of Model I (red) and Model II (blue), $\delta=-1$. (a) Scalar energy $\tilde\Omega_\phi=\rho_\phi/(3H_0^2\Mpl^2)$ (solid) and bare potential (dotted), with $z_t$ dashed; (b) $H/(1+z)$ compared with the $\Lambda$CDM best fit; (c) deceleration parameter, with $z_t$ dashed; (d) trap strength $m_{\rm eff}^2/H^2$ at the field, with $\zrel$ dashed and the threshold of (G2) dotted: trapped ($\gg1$), a short tachyonic climb ($<0$), then the plateau.}\label{fig:bestfit}
\end{figure}

\begin{figure}[t]
\includegraphics[width=0.9\textwidth]{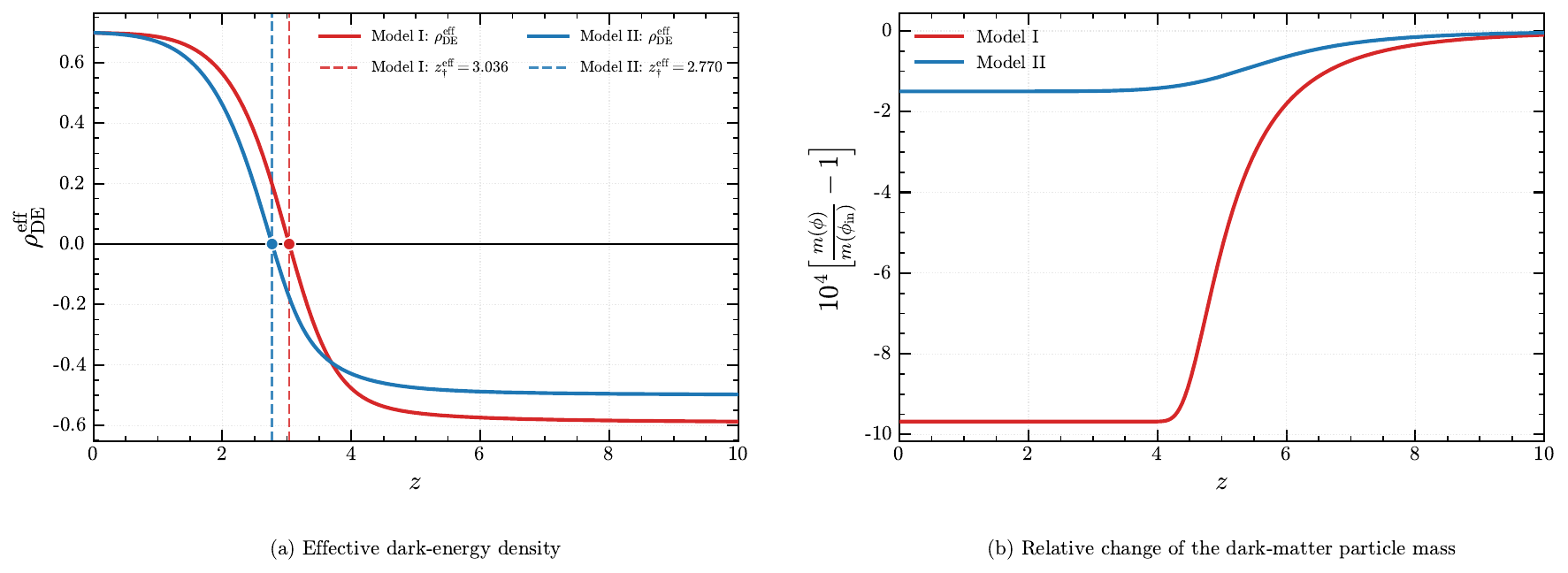}
\caption{(a) Effective dark-energy density $\rho_{\rm DE}^{\rm eff}$ inferred with CDM of constant (trapped) mass, in units of $3H_0^2\Mpl^2$, for Model I (red) and Model II (blue); the dashed lines mark its zero crossings, $z=3.04$ (I) and $2.77$ (II). (b) Relative change of the dark-matter particle mass, $m(\phi)/m(\phi_{\rm in})-1$, in units of $10^{-4}$.}
\label{fig:energy}
\end{figure}

The resulting expansion histories are shown in Fig.~\ref{fig:bestfit}. Up to the present, $\dot H<0$ (the largest value of $\dot H/H^2$ is $-0.45$ in both models), the deceleration parameter never falls below $-0.548$ (I) and $-0.552$ (II), the total density stays positive, and the universe is matter dominated at $z=20$. The CDM mass changes by only $0.10\%$ (I) and $0.015\%$ (II) across the transition (Fig.~\ref{fig:energy}b), so the late-time matter density is essentially that of a minimally coupled model. Today $w_\phi=-1.0005$ (I) and $-1.0035$ (II); the slow power-law approach to the plateau in Model II leaves a slightly larger phantom tail.

The scalar energy density $\rho_\phi=V-\tfrac12\dot\phi^2$ and the bare potential are shown in Fig.~\ref{fig:bestfit}a; Fig.~\ref{fig:energy} shows the effective dark-energy density, defined below, and the mass of the dark-matter particles.  Because the coupling exchanges energy between the two components, the split of the dark sector into dark matter and dark energy is not unique. An observer who assumes CDM of constant mass, normalized to the trapped value that the CMB measures, infers the effective dark-energy density
\begin{equation*}
\rho_{\rm DE}^{\rm eff}=\rho_\phi-\big[m(\phi_{\rm in})-m(\phi)\big]\,n ,
\end{equation*}
with $n$ the CDM number density. The correction peaks near release, at $0.037$ (I) and $0.006$ (II) in units of $3H_0^2\Mpl^2$, or $7\%$ and $1\%$ of $|\rho_\phi|$ there. It moves the zero crossing of the dark-energy density only from $z_\dagger=3.06$ to $3.04$ in Model I, and by less than $0.003$ in Model II. If the CDM mass is instead normalized today, $\rho_{\rm DE}^{\rm eff}=\rho_\phi$ after release.

The particle mass falls by $0.10\%$ (I) and $0.015\%$ (II) as the field leaves the bump. It starts to decrease before release, as the trapping maximum moves outwards, and $80\%$ of the change happens between $z\simeq6.7$ and $4.5$ (I) and between $z\simeq8.0$ and $4.4$ (II). This mass history is what distinguishes the model from an uncoupled phantom with the same expansion history. It is too small to affect the CMB, which sees the trapped mass.

\begin{figure}[!htb]
\includegraphics[width=0.9\textwidth]{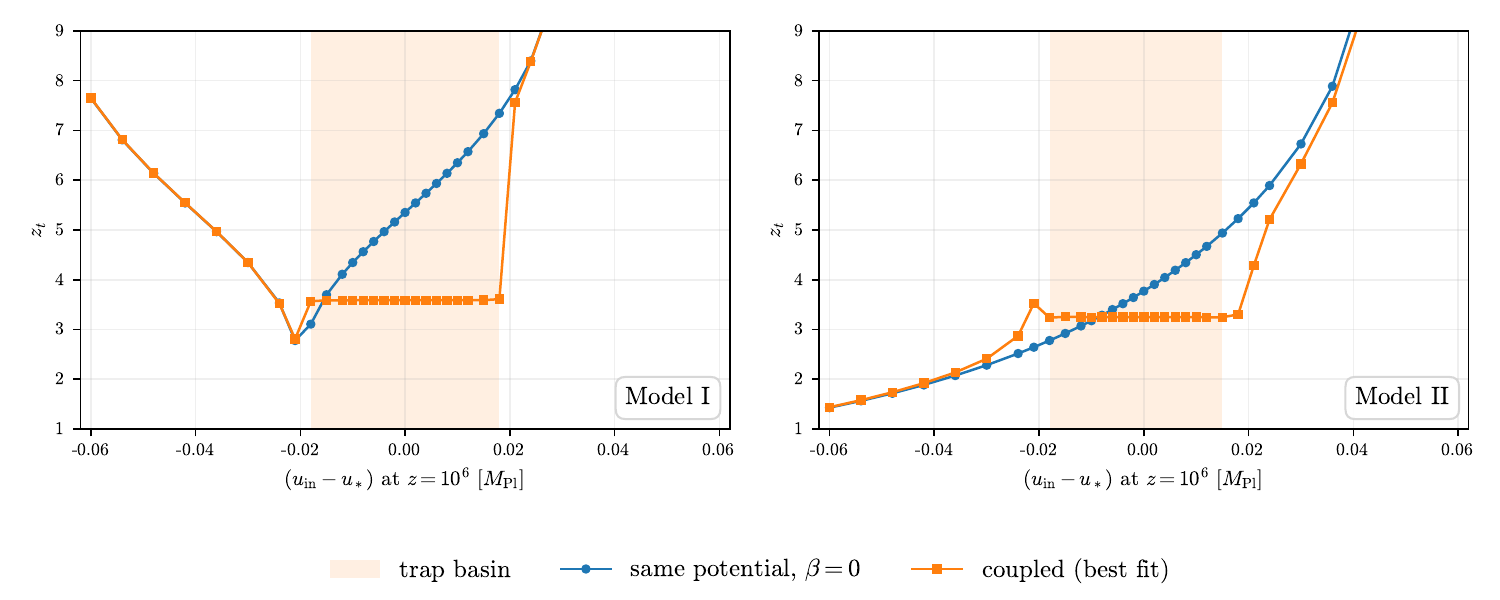}
\caption{Transition redshift $z_t$ (zero of the potential) against the initial field $u_{\rm in}-u_*$, set at $z=10^6$ before the trap forms, for the coupled best fits (squares) and for the same potentials with $\beta=0$ (circles): Model I (left) and Model II (right). The shaded band is the trap basin, where $z_t$ changes by less than $0.05$; outside it the field is not captured.}\label{fig:ic}
\end{figure}

To test the dependence on initial conditions, we note first that before the trap forms Hubble friction freezes the field: at $z=10^6$, $m_{\rm eff}^2/H^2=0.3$ (I) and $0.1$ (II), and the trap forms only near $z\approx3\times10^5$ and $10^5$. We therefore set the field at $z=10^6$, at $u_{\rm in}=u_*+\Delta u$ over a fixed range $|\Delta u|\le0.06\,\Mpl$, keep the parameters of the Lagrangian fixed for every start, and repeat the scan with $\beta=0$ (Fig.~\ref{fig:ic}). Without the coupling, $z_t$ follows the initial field throughout. With it, every start in a basin of width $\simeq0.036\,\Mpl$ (I) and $0.033\,\Mpl$ (II), about seven bump widths, is captured and released at the same $z_t$, to within $0.022$ (I) and $0.013$ (II); over the same window the uncoupled $z_t$ spans $3.1$--$7.3$ and $2.8$--$4.9$. Initial velocities up to the nucleosynthesis bound change $z_t$ by less than $3\times10^{-5}$, against $0.05$ and $0.03$ without the coupling. Outside the basin the field is not captured and $z_t$ follows the uncoupled value.

The coupling therefore replaces a tuned initial value by a basin of finite width: the field must start within $\simeq0.02\,\Mpl$ of the bump, but anywhere there it gives the same history, whereas on a $\tanh$ step with Hubble friction alone a shift of $0.005\,\Mpl$ moves $z_t$ by about one (Appendix~\ref{app:validation}). Both best fits pass (G5) by a wide margin, with $|\Delta z_t|<0.004$. Kicks far beyond the nucleosynthesis bound, $|v|=0.05$ at $z=3000$, are absorbed by Model I but move the $z_t$ of Model II to $7.0$ or $2.2$; making Model II robust to such kicks requires $\beta\gtrsim6\times10^{-4}$, where it fits the data worse than $\Lambda$CDM ($\chi^2\approx66.9$ with $H_0$ refitted).

In the future, both models approach $\Omega_\phi=1$ and $\dot H/H^2\to0$, and the boundedness of the potential replaces the Big Rip of unbounded phantom models with a de Sitter end state. The approach is, however, mildly super-accelerating. Once matter has diluted, the phantom kinetic term dominates $\dot H$, because $v$ decays only as a power law while $\Omega_m\propto e^{-3N}$. In Model II, $\dot H$ turns positive about $2.5$ e-folds from now and peaks at $\dot H/H^2=2.5\times10^{-4}$ ($w_{\rm eff}\ge-1.0002$); in Model I this happens only after about $14$ e-folds and at the $10^{-19}$ level. In both models $\dot H/H^2$ eventually decays, as $N^{-3/2}$ in Model II and as $1/(N^2\ln N)$ in Model I, so its integral converges and $H$ tends to a constant (Appendix~\ref{app:dsa}). With this qualification for the far future, both models pass all the requirements (G0)--(G7).

\section{Observational constraints}\label{sec:data}

We combine four data sets. The first is the 22 binned Union3 distance moduli with their inverse covariance, with the offset profiled~\cite{Rubin:2023jdq}. The second is the 13 DESI DR2 BAO measurements of $D_V/r_d$, $D_M/r_d$ and $D_H/r_d$ for $0.295\le z\le 2.33$, including Lyman-$\alpha$, with the full covariance~\cite{DESI:2025zgx}. The third is 32 cosmic-chronometer $H(z)$ values from the compilation of Ref.~\cite{Moresco:2022phi} and references therein, 15 of them with the covariance of Ref.~\cite{Moresco:2020fbm} (statistical, metallicity, IMF and stellar-population-model terms), excluding BAO-derived $H(z)$. The last is the Planck 2018, distance priors on the shift parameter $R$, the acoustic scale $l_A$ and $\omega_b$, $(R,l_A,\omega_b)=(1.7502\pm0.0046,\,301.471\pm0.0895,\,0.02236\pm0.00015)$, with their correlations~\cite{Chen:2018dbv}, from TT,TE,EE+lowE~\cite{Planck:2018vyg}. In total there are $N=70$ data points.

Before recombination the physics is that of $\Lambda$CDM with the trapped CDM density. We compute $z_*$ from the fitting formula of Ref.~\cite{Hu:1995en} and $r_s(z_*)$ by direct integration. The sound horizon is calibrated once, by a factor $1.0011$, so that the Planck TT,TE,EE+lowE $\Lambda$CDM parameters ($\omega_b=0.02236$, $\omega_c=0.1202$, $H_0=67.27$~\cite{Planck:2018vyg}) reproduce the central $l_A$; these parameters then give $\chi^2_{\rm CMB}=0.01$ and $R=1.7503$. The BAO scale $r_d$ follows from $\omega_b$ and the early $\omega_{cb}\equiv\omega_b+\omega_c$ through Eq.~(16) of Ref.~\cite{BOSS:2014hhw}, which gives $147.02$~Mpc for the Planck parameters (Planck: $147.05$). The CMB thus anchors the BAO, as in Refs.~\cite{Akarsu:2025gwi,Akarsu:2025dmj}.

Table~\ref{tab:fits} lists the best fits for $\delta=-1$, found by Nelder--Mead minimization and reproduced by the best samples of the Markov chains described below. The priors are flat, with a trapping prior $\beta\ge1.5\times10^{-4}$ for Model II. Both models improve on $\Lambda$CDM. With one extra parameter, Model I gives $\Delta\chi^2=-4.97$ ($\Delta{\rm AIC}=-2.97$, $\Delta{\rm BIC}=-0.72$) and Model II gives $\Delta\chi^2=-3.65$ ($\Delta{\rm AIC}=-1.65$, $\Delta{\rm BIC}=+0.60$). In both, the gain comes from fitting the CMB and DESI together ($\Delta\chi^2_{\rm CMB}\approx-3.2$ to $-3.3$, $\Delta\chi^2_{\rm DESI}\approx-0.8$ to $-1.6$): the negative dark-energy phase at $z\gtrsim3$ lets a Planck-like $\omega_c\approx0.120$ coexist with the DESI distances. The best-fit parameters themselves pass all the requirements of Sec.~\ref{sec:dynamics}.

The result does not depend on the choice of supernova sample. Table~\ref{tab:snswap} repeats the fits with Union3 replaced by Pantheon+ (1590 light curves with $z>0.01$, statistical plus systematic covariance, without the SH0ES Cepheid calibration)~\cite{Scolnic:2021amr,Brout:2022vxf} or by the DES five-year sample recalibrated with Dovekie (1820 supernovae)~\cite{DES:2024jxu,DES:2025sig}. The other data are unchanged, and the supernova offset is profiled in each case. $\Delta\chi^2$ changes by at most $0.26$, the supernovae themselves contribute $|\Delta\chi^2_{\rm SN}|<0.8$, the best-fit $\beta$ of Model I stays at $(9.5$--$9.7)\times10^{-4}$, that of Model II stays at the trapping bound, and every $H_0$ moves by at most $0.06\,{\rm km\,s^{-1}Mpc^{-1}}$. In all three cases the preference comes from DESI and the CMB. With the unbinned samples $\Delta$BIC turns positive only because its penalty grows as $\ln N$, and $N$ is then dominated by supernovae that do not constrain $\beta$; $\Delta$AIC changes by less than $0.3$. We do not combine the samples, since they share many supernovae.

\begin{table}[t]
\caption{Best fits to Union3 + DESI DR2 + CC + Planck distance priors ($N=70$), $\delta=-1$. $\Delta$ is relative to $\Lambda$CDM; $k$ is the number of free parameters, $\omega_b,\omega_c,H_0$ and, for the models, $\beta$; the quantities below them are derived, with $z_{\rm acc}$ the onset of acceleration, CC denotes cosmic chronometers. Model II includes the trapping prior $\beta\ge1.5\times10^{-4}$.}\label{tab:fits}
\begin{ruledtabular}
\begin{tabular}{lccc}
 & $\Lambda$CDM & Model I & Model II\\\hline
$\chi^2_{\rm Union3}$ & 28.42 & 28.46 & 28.97\\
$\chi^2_{\rm DESI}$ & 12.14 & 10.59 & 11.32\\
$\chi^2_{\rm CC}$ & 14.94 & 14.77 & 14.78\\
$\chi^2_{\rm CMB}$ & 3.33 & 0.03 & 0.10\\
$\chi^2_{\rm tot}$ ($k$) & 58.83 (3) & 53.86 (4) & 55.18 (4)\\
$\Delta\chi^2$ & -- & $-4.97$ & $-3.65$\\
$\Delta$AIC / $\Delta$BIC & -- & $-2.97$ / $-0.72$ & $-1.65$ / $+0.60$\\\hline
$\omega_b$ & 0.02253 & 0.02237 & 0.02232\\
$\omega_c$ & 0.1177 & 0.1199 & 0.1206\\
$H_0$ [${\rm km\,s^{-1}Mpc^{-1}}$] & 68.39 & 68.80 & 69.03\\
$10^4\beta$ & -- & 9.7 & 1.5\\\hline
\multicolumn{4}{l}{\emph{derived}}\\
$\Omega_{m0}$ & 0.301 & 0.302 & 0.301\\
$\zrel$, $z_t$, $z_\dagger$ & -- & 6.44, 3.59, 3.06 & 9.33, 3.25, 2.77\\
$z_{\rm acc}$ & 0.67 & 0.67 & 0.68
\end{tabular}
\end{ruledtabular}
\end{table}

\begin{table}[t]
\caption{Fits with each supernova sample in turn, the other data (DESI DR2, CC, Planck distance priors) unchanged. $N_{\rm SN}$ and $N$ are the numbers of supernova data and of all data; $\Delta$ is relative to $\Lambda$CDM fitted to the same data, with the supernova part of $\Delta\chi^2$ in brackets; $H_0$ in ${\rm km\,s^{-1}Mpc^{-1}}$. Model II includes the trapping prior $\beta\ge1.5\times10^{-4}$.}\label{tab:snswap}
\begin{ruledtabular}
\begin{tabular}{lcccccccccc}
 & & & \multicolumn{2}{c}{$\Lambda$CDM} & \multicolumn{3}{c}{Model I} & \multicolumn{3}{c}{Model II}\\
SN sample & $N_{\rm SN}$ & $N$ & $\chi^2$ & $H_0$ & $\Delta\chi^2$ ($\Delta\chi^2_{\rm SN}$) & $\Delta$AIC / $\Delta$BIC & $H_0$ & $\Delta\chi^2$ ($\Delta\chi^2_{\rm SN}$) & $\Delta$AIC / $\Delta$BIC & $H_0$\\\hline
Union3 (binned) & 22 & 70 & 58.83 & 68.39 & $-4.97$ ($+0.04$) & $-2.97$ / $-0.72$ & 68.80 & $-3.65$ ($+0.55$) & $-1.65$ / $+0.60$ & 69.03\\
Pantheon+ & 1590 & 1638 & 1436.24 & 68.38 & $-5.02$ ($-0.02$) & $-3.02$ / $+2.38$ & 68.79 & $-3.65$ ($+0.57$) & $-1.65$ / $+3.76$ & 69.03\\
DES-Dovekie & 1820 & 1868 & 1665.59 & 68.34 & $-4.98$ ($+0.02$) & $-2.98$ / $+2.55$ & 68.75 & $-3.39$ ($+0.77$) & $-1.39$ / $+4.15$ & 68.97
\end{tabular}
\end{ruledtabular}
\end{table}

We sampled the posteriors with emcee~\cite{Foreman-Mackey:2012any}, running four independent chains per model from dispersed starting points with different seeds (24 walkers each, differential-evolution moves). The priors are flat: $\omega_b\in[0.0215,0.0232]$, $\omega_c\in[0.105,0.135]$, $H_0\in[62,78]\,{\rm km\,s^{-1}Mpc^{-1}}$, and $\beta\in[1.5\times10^{-4},5\times10^{-3}]$ (I) or $[1.5\times10^{-4},2\times10^{-3}]$ (II), where the lower edge of $\beta$ is the trapping prior. Each chain was stopped once it was longer than 50 autocorrelation times with a stable estimate of that time. Across the four chains the Gelman--Rubin statistic is $\hat R-1<10^{-3}$ for every parameter, and the effective sample sizes are $1.4\times10^4$ (I) and $8.8\times10^3$ (II). The samples were analysed with GetDist~\cite{Lewis:2019xzd}.

\begin{figure}[t]
\includegraphics[width=0.85\textwidth]{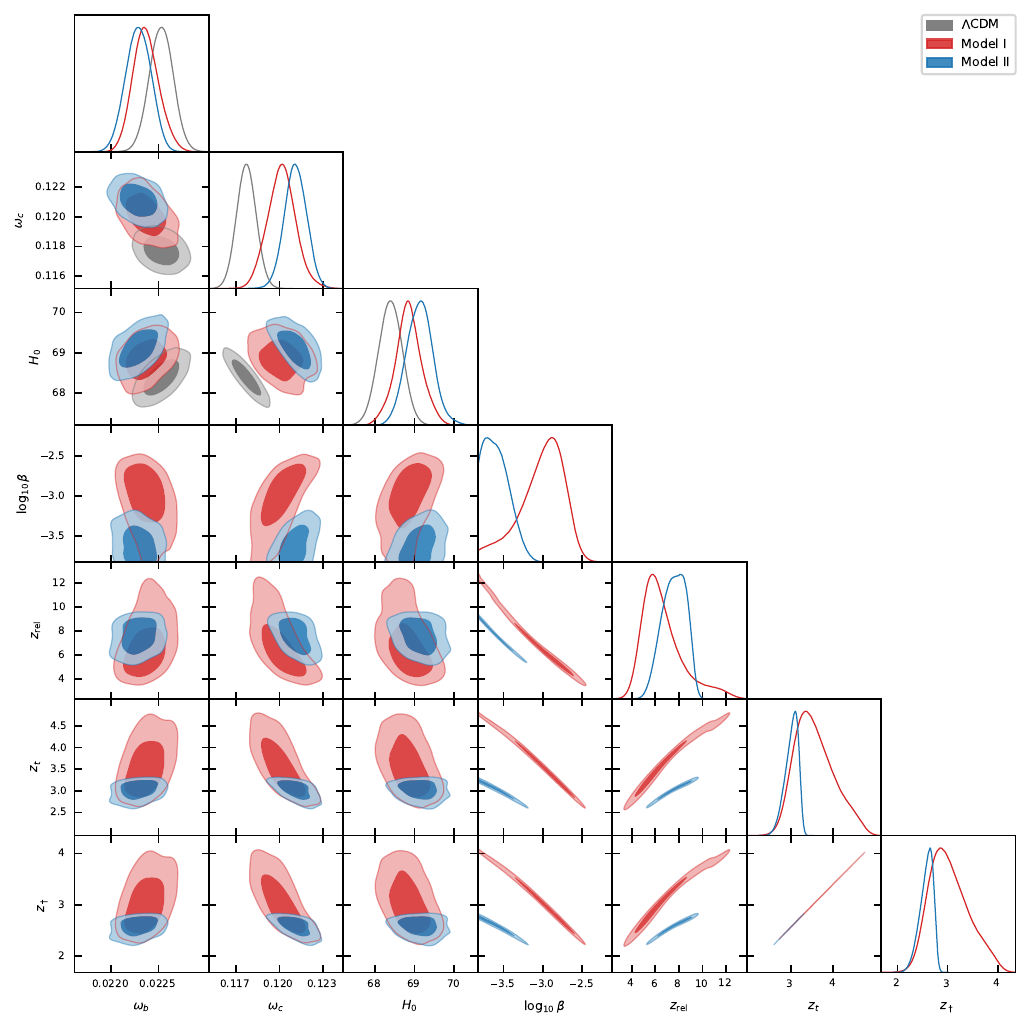}
\caption{Marginalized posteriors ($68\%$ and $95\%$ contours) for $\Lambda$CDM (gray), Model I (red) and Model II (blue): the free parameters $\omega_b$, $\omega_c$, $H_0$ and $\beta$ (sampled with a flat prior in $\beta$ and shown as $\log_{10}\beta$), and the derived redshifts of release ($z_{\rm rel}$), of the zero of the potential ($z_t$) and of the sign switch of the scalar energy density ($z_\dagger$). For the two models all quantities are shown from 800 random samples of the four-chain posteriors; the lower edge of $\log_{10}\beta$ is the trapping prior. The narrow bands in the redshift panels reflect the release formula~\eqref{eq:zrel}: the coupling fixes $z_{\rm rel}$, and with it $z_t$ and $z_\dagger$.}\label{fig:post}
\end{figure}

Table~\ref{tab:post} and Fig.~\ref{fig:post} give the results, including the coupling and the derived redshifts; the best samples reproduce the fits of Table~\ref{tab:fits}. Both models raise $\omega_c$ by $0.0024$--$0.0033$ relative to $\Lambda$CDM, to Planck-like values, and $H_0$ by $0.46$ and $0.76\,{\rm km\,s^{-1}Mpc^{-1}}$. In Model I the coupling is bounded from above, $\beta<2.5\times10^{-3}$ at $95\%$, and its posterior peaks inside the prior. In Model II it piles up against the trapping prior: with the bump width fixed, that model prefers the weakest coupling that still traps the field, while with the width free it sits deep in the trapped regime (Sec.~\ref{sec:discussion}). Every one of 200 random posterior samples of each model passes (G1)--(G4) and (G7), and (G5) holds for all 32 tested samples of both models, with $|\Delta z_t|<0.002$ (I) and $<0.004$ (II). In an earlier single-chain analysis, the test with kicks far beyond the nucleosynthesis bound was passed by $88\%$ of the Model I samples and by none of Model II.

\begin{table*}[t]
\caption{Posterior medians and $68\%$ intervals from four independent chains per model (Union3 + DESI DR2 + CC + Planck distance priors, $\delta=-1$, fixed shapes; $H_0$ in ${\rm km\,s^{-1}Mpc^{-1}}$). The last rows give the length of each chain in autocorrelation times, the largest Gelman--Rubin $\hat R$ across the four chains, the effective sample size, and the fraction of random posterior samples passing the requirements of Sec.~\ref{sec:dynamics} (200 samples; 32 for G5). The free parameters are $\omega_b$, $\omega_c$, $H_0$ and $\beta$; the derived redshifts are computed from 800 (I) and 200 (II) samples.}\label{tab:post}
\begin{ruledtabular}
\begin{tabular}{lccc}
 & $\Lambda$CDM & Model I & Model II\\\hline
$\omega_b$ & $0.02253\pm0.00012$ & $0.02236\pm0.00013$ & $0.02229\pm0.00013$\\
$\omega_c$ & $0.1177\pm0.0007$ & $0.1201^{+0.0010}_{-0.0009}$ & $0.1210^{+0.0008}_{-0.0007}$\\
$H_0$ & $68.39\pm0.30$ & $68.85\pm0.33$ & $69.15\pm0.31$\\
$10^4\beta$ & -- & $11.2^{+7.0}_{-5.8}$ & $2.5^{+1.3}_{-0.7}$\\
$10^4\beta$ (95\%) & -- & $<25$ & $<5.7$\\\hline
\multicolumn{4}{l}{\emph{derived}}\\
$z_{\rm rel}$ & -- & $6.2^{+1.9}_{-1.1}$ & $7.6^{+1.2}_{-1.1}$\\
$z_t$ & -- & $3.50^{+0.54}_{-0.39}$ & $3.04^{+0.15}_{-0.18}$\\
$z_\dagger$ & -- & $2.98^{+0.45}_{-0.33}$ & $2.59^{+0.13}_{-0.16}$\\\hline
chain length$/\tau$ & 134--211 & 126--166 & 56--121\\
max $\hat R$ (4 chains) & 1.0003 & 1.0004 & 1.0009\\
effective samples & 15300 & 14400 & 8800\\
(G1)--(G4), (G7) / (G5) & -- & $100\%$ / $100\%$ & $100\%$ / $100\%$
\end{tabular}
\end{ruledtabular}
\end{table*}

\section{Growth of structure and the repulsive fifth force}\label{sec:growth}

CDM particles with the action $-\int m(\phi)\,d\tau$ move, in Newtonian gauge and on sub-horizon scales, as
\begin{equation}
\dot{\mathbf v}+H\mathbf v+\alpha\dot\phi\,\mathbf v=-\frac1a\nabla\big(\Psi+\alpha\,\delta\phi\big),\qquad \alpha\equiv\frac{d\ln m}{d\phi}.
\end{equation}
In the quasi-static limit ($k\gg aH$, $k/a\gg|m_{\rm eff}|$) Eq.~\eqref{eq:kg} gives $\nabla^2\delta\phi/a^2=-\alpha\rho_c\delta_c$, with the opposite sign to a canonical field. The CDM and baryon contrasts then obey
\begin{align}
\delta_c''+(2+\ell+\tilde\alpha u')\,\delta_c'&=\tfrac32\big[(1-2\tilde\alpha^2)\,\Omega_c\delta_c+\Omega_b\delta_b\big],\label{eq:growthc}\\
\delta_b''+(2+\ell)\,\delta_b'&=\tfrac32\big[\Omega_c\delta_c+\Omega_b\delta_b\big],\label{eq:growthb}
\end{align}
with $\tilde\alpha=\Mpl\alpha=\beta b'/(1+\beta b)$ and $\Omega_x(N)=\rho_x/(3H^2\Mpl^2)$. The exchange of a wrong-sign scalar is repulsive: between CDM particles $G_{\rm eff}/G=1-2\tilde\alpha^2$, whereas coupled quintessence gives $1+2\tilde\alpha^2$~\cite{Amendola:1999er}, as for other long-range scalar interactions between dark-matter particles~\cite{Farrar:2003uw}. Structure growth with field--fluid and curvature--matter couplings has been analysed in Refs.~\cite{Chatterjee:2024duy,Chatterjee:2025htd}. Baryons feel only gravity. The quasi-static limit holds on the scales of interest: at $k=0.1\,h\,{\rm Mpc}^{-1}$ today $(k/aH)^2\sim10^5$, while $|m_{\rm eff}^2/H^2|\le10^2$ along both histories (Fig.~\ref{fig:bestfit}d).

To normalize the growth, we start the growing mode at $z=500$ and take $\sigma_8$ there from CAMB~\cite{Lewis:1999bs}, with the model's $\omega_b$, early $\omega_c$ and $h$ and the Planck 2018 values $\ln(10^{10}A_s)=3.044$, $n_s=0.9649$~\cite{Planck:2018vyg}. This is legitimate because at $z\ge500$ the field is still trapped and the potential is negligible, so the model evolves as $\Lambda$CDM with the trapped CDM density. Equations~\eqref{eq:growthc} and~\eqref{eq:growthb} ignore neutrino free streaming and the residual radiation at $z=500$. We absorb both in a constant factor ($0.978$) fixed by a $\Lambda$CDM twin with the same $\omega_b$, $\omega_c$ and $h$; with it our $\sigma_8(z)$ for $\Lambda$CDM agrees with CAMB to $0.03\%$ for $0\le z\le2$. The redshift-space-distortion (RSD) observable is $f\sigma_8=\sigma_8\,(\rho_c\delta_c'+\rho_b\delta_b')/(\rho_c\delta_c+\rho_b\delta_b)$. For weak lensing we use $S_8=\sigma_8\,(\Omega_{m0}/0.3)^{1/2}$.

\begin{table}[t]
\caption{Growth at the best fits of Table~\ref{tab:fits}. $\chi^2_{\rm RSD}$: six SDSS DR16 RSD-only $f\sigma_8$ values (diagonal)~\cite{eBOSS:2020yzd}. Weak-lensing pulls: $(S_8-S_8^{\rm WL})/\sigma$ for DES Y3 3$\times$2pt ($0.776\pm0.017$)~\cite{DES:2021wwk}, DES Y6 3$\times$2pt ($0.789\pm0.012$)~\cite{DES:2026fyc}, KiDS-1000 ($0.759^{+0.024}_{-0.021}$)~\cite{KiDS:2020suj} and KiDS-Legacy ($0.815^{+0.016}_{-0.021}$)~\cite{Wright:2025xka}, all from $\Lambda$CDM analyses.}\label{tab:growth}
\begin{ruledtabular}
\begin{tabular}{lccc}
 & $\Lambda$CDM & Model I & Model II\\\hline
$\sigma_8$ & 0.803 & 0.826 & 0.837\\
$S_8$ & 0.804 & 0.828 & 0.838\\
$\sigma_8$ without fifth force & -- & 0.828 & 0.837\\
min $G_{\rm eff}/G$ ($z$) & -- & 0.972 (5.3) & 0.9992 (6.7)\\
$\chi^2_{\rm RSD}$ (6 points) & 6.55 & 6.01 & 6.05\\
pull DES Y3/DES Y6/KiDS-1000 & 1.7/1.3/1.9 & 3.1/3.3/2.9 & 3.7/4.1/3.3\\
pull KiDS-Legacy & $-0.5$ & 0.8 & 1.5
\end{tabular}
\end{ruledtabular}
\end{table}

\begin{figure}[t]
\includegraphics[width=0.85\textwidth]{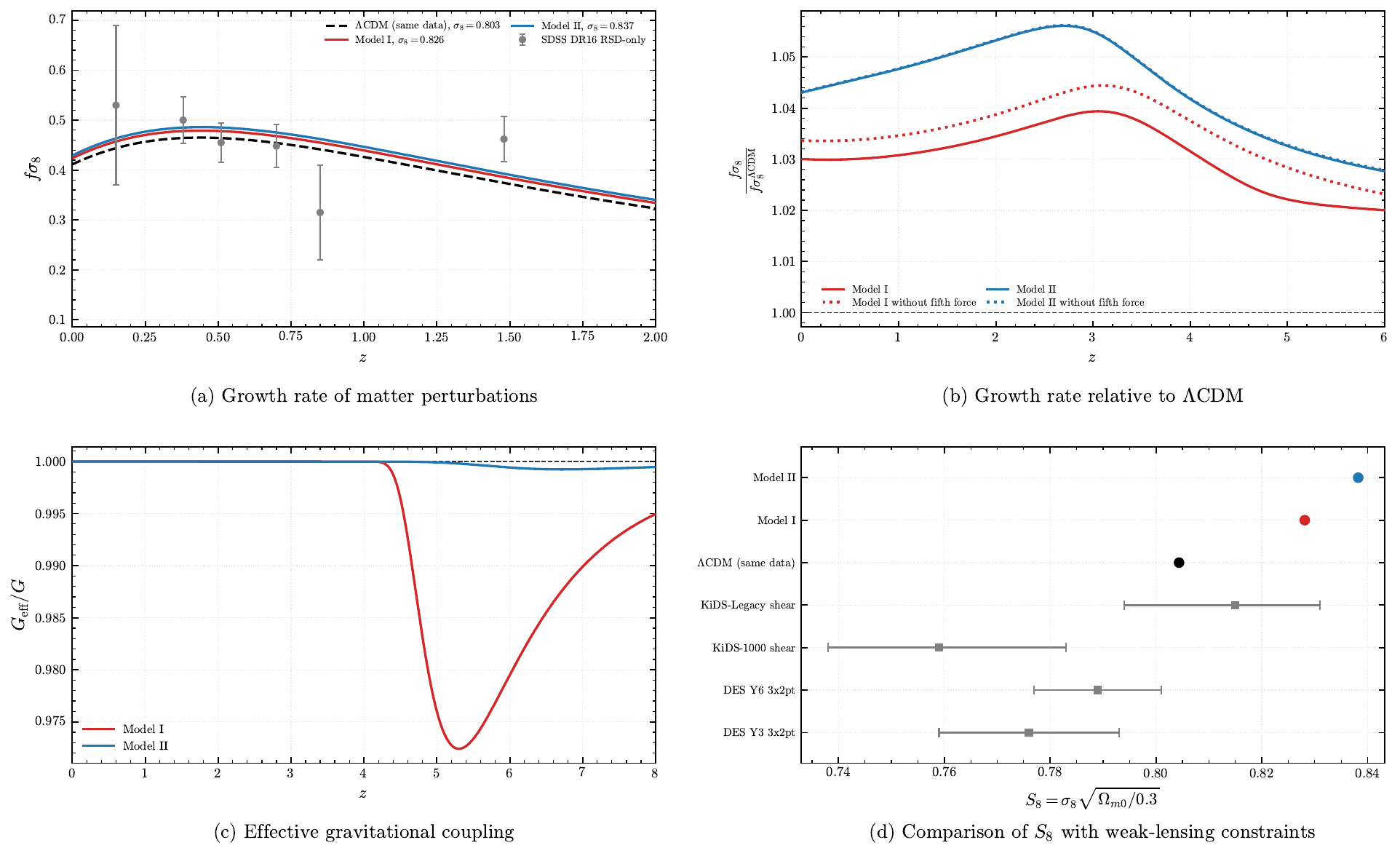}
\caption{Growth at the best fits. (a) $f\sigma_8(z)$ with the SDSS DR16 RSD-only values; (b) ratio to the $\Lambda$CDM fit to the same data, with (solid) and without (dotted) the fifth force; (c) $G_{\rm eff}/G$ for CDM; (d) $S_8$ compared with weak-lensing results obtained in $\Lambda$CDM.}\label{fig:growth}
\end{figure}

Table~\ref{tab:growth} and Fig.~\ref{fig:growth} summarize the growth at the best fits. The fifth force is transient and weak. $G_{\rm eff}/G$ dips to $0.972$ near $z\approx5$ in Model I, shortly after release, as the field crosses the steep side of the bump, and only to $0.9992$ in Model II; it lowers $\sigma_8$ by $0.3\%$ and by about $0.01\%$, respectively. The models nevertheless predict more structure than $\Lambda$CDM fitted to the same data, by $3$--$4\%$ in $\sigma_8$. Two background effects cause this: the higher $\omega_c\approx0.120$ that the CMB prefers once the AdS-like phase reconciles it with DESI, and the slower expansion during that phase, when $f\sigma_8$ exceeds its $\Lambda$CDM value by up to $4$--$6\%$ around $z\approx3$. The SDSS growth rates cannot tell the three models apart.

For $S_8$, the models move away from DES Y3, DES Y6 and KiDS-1000, to $3$--$4\sigma$. Against the DES Y6 3$\times$2pt value they lie $3.3\sigma$ (I) and $4.1\sigma$ (II) high, compared with $1.3\sigma$ for $\Lambda$CDM fitted to the same data, while they remain consistent with KiDS-Legacy ($0.8\sigma$ and $1.5\sigma$). These models therefore do not ease the $S_8$ tension; that would need a repulsive coupling active at lower redshift.

The quasi-static treatment is confirmed beyond its range of validity by Appendix~\ref{app:pert}, which solves the full linear equations in Newtonian gauge. It gives $\sigma_8=0.8259$ (I) and $0.8367$ (II), against $0.8257$ and $0.8366$ in the quasi-static limit, and $f\sigma_8(0)$ agrees to $0.3\%$. The growth relative to the $\Lambda$CDM twin does not depend on $k$ for $k\ge3\times10^{-3}\,{\rm Mpc}^{-1}$ and differs only on horizon scales (Fig.~\ref{fig:pert}a). 
 
\section{Discussion: an early transition and its robustness}\label{sec:discussion}

At the best fits the potential crosses zero at $z_t\approx3.2$--$3.6$ and the scalar energy density at $z_\dagger\approx2.8$--$3.1$. Both crossings come earlier than the $z_t\approx2.1$ that the uncoupled phantom model needs for $H_0\approx73$~\cite{Akarsu:2025gwi}, and a late transition is strongly disfavoured: in Model I, $\beta=10^{-2}$ gives $z_t\approx2$ and, even with $H_0$ refitted at fixed $\omega_b$ and $\omega_c$, $\chi^2=221$. This agrees with the finding that the DESI Lyman-$\alpha$ BAO are closer to $\Lambda$CDM than to Ph-$\Lambda_s$CDM~\cite{Akarsu:2025dmj}. Accordingly $H_0$ rises only to $68.8$--$69.0$, and with these data the models do not resolve the $H_0$ tension. We have not included a local $H_0$ prior~\cite{Riess:2021jrx}, which would be in strong tension with the rest of the data within these models.

The depth of the AdS-like phase is only weakly constrained. With $\delta$ free (allowed down to $-3$), both models run to the bound $\delta=-3$ with a small gain; Model I then reaches $\chi^2=53.35$ and still passes all the requirements. We therefore report the mirror case $\delta=-1$, which saves one parameter.

Without the trapping prior, Model II prefers a vanishing coupling ($\beta\simeq2\times10^{-5}$, $\chi^2=54.58$), where the field is held by Hubble friction alone and the history again depends on the initial field; imposing a genuine trap costs $\Delta\chi^2=+0.6$. Model I needs no prior, since its best fit lies deep in the trapped regime. In both models the trapped histories preferred by the data are those with an early release ($\zrel\approx6$--$9$). This requires narrow bumps, because at fixed $\zrel$ the trap strength~\eqref{eq:trapstrength} grows as $1/\gamma$.

\begin{figure}[t]
\includegraphics[width=0.9\textwidth]{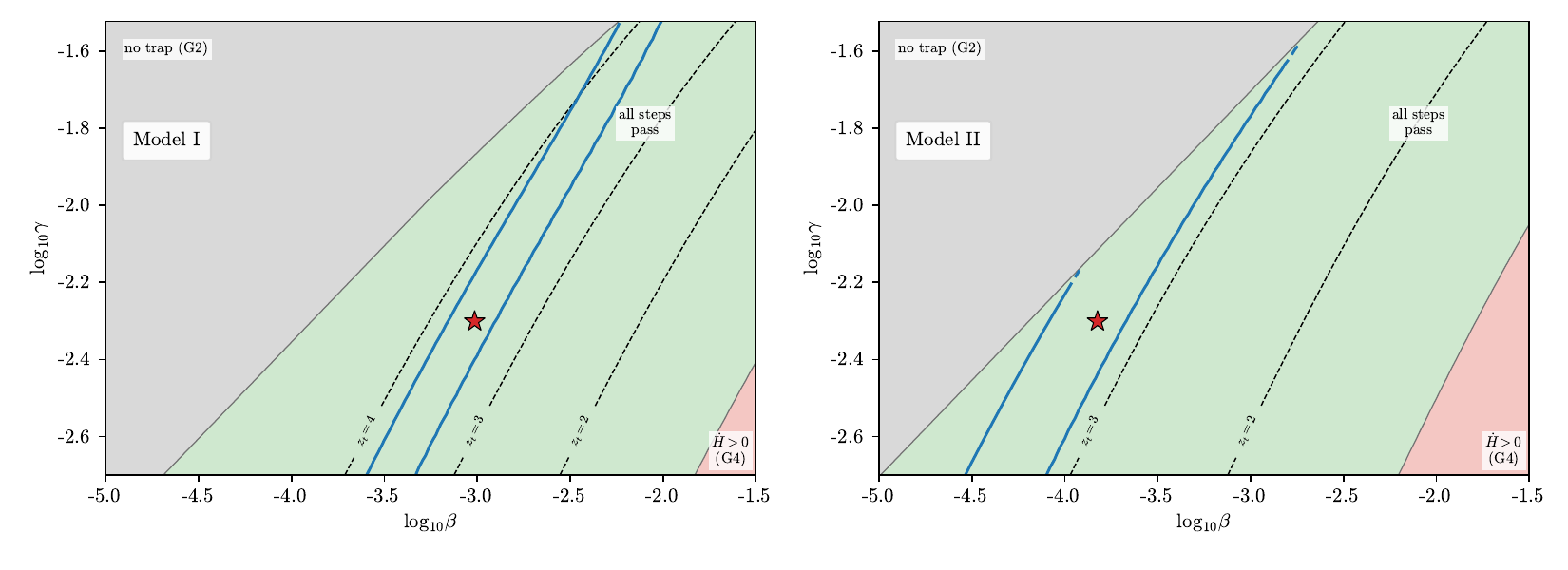}
\caption{The $(\beta,\gamma)$ plane at the best-fit $(\omega_b,\omega_c,h)$, other shape parameters fixed: no trap (G2 fails, grey), super-acceleration before today (G4 fails, red), and every requirement passing, including (G5) (green). Dashed: contours of $z_t$. Blue: $\chi^2=\chi^2_{\Lambda\rm CDM}$; the model fits better than $\Lambda$CDM in the band they enclose. Star: the best fit.}\label{fig:bw}
\end{figure}

Figure~\ref{fig:bw} maps the requirements over $10^{-5}\le\beta\le10^{-1.5}$ and $0.002\le \gamma\le0.03$ at the best-fit $(\omega_b,\omega_c,h)$, with the other shape parameters fixed. The trap fails (G2) where $\beta$ falls below a line $\beta\propto \gamma^2$, as Eq.~\eqref{eq:trapstrength} predicts, and at large $\beta$ and small $\gamma$ the release comes so late that (G4) fails. In between, every requirement passes, including (G5), at $2271$ (I) and $2448$ (II) of the $4096$ grid points. The contours of $z_t$ follow lines of constant release redshift, $\beta\propto \gamma$ (Eq.~\eqref{eq:zrel}), and the data select a narrow band around $z_t\approx3$--$4$ in which $\chi^2$ is below its $\Lambda$CDM value even without refitting the other parameters. The width $\gamma=0.005$ is therefore not special:  for every width up to $\gamma\simeq0.015$, any $\beta$ that places the release at $z\sim6$--$9$ passes all the requirements, while for wider bumps (G2) excludes the weaker couplings in that window.

The shape parameters were first fixed after scans that looked at the data; with $\sigma=0.14$, for instance, Model I reduced to $\Lambda$CDM. To test this choice we also sampled the posteriors with the bump width $\gamma$ and the well width $\sigma$ (I) or the steepness $\lambda$ (II) free, keeping the position of the bump, $u_*=0.02$ (I) or $\lambda u_*=-1$ (II), fixed. The priors are flat, $\gamma\in[0.002,0.02]$, $\sigma\in[0.02,0.15]$, $\lambda\in[5,60]$ and $\beta\in[10^{-5},10^{-2}]$, with a trap prior $\beta\ge6\gamma^2$ that scales the fixed-shape bound with the trap strength~\eqref{eq:trapstrength}; three independent chains per model give $\hat R-1<10^{-3}$ (Table~\ref{tab:free}).

The data do constrain the shapes: $\gamma\simeq0.012\pm0.006$ in both models, $\sigma=0.040\pm0.012$, and $\lambda=45^{+10}_{-11}$, whose posterior extends to the upper edge of its prior, so that its upper bound is prior dependent. Of the fixed values, $\sigma=0.05$ lies within its $68\%$ interval, while $\gamma=0.005$ and $\lambda=20$ lie below theirs. The cosmological parameters barely move ($H_0=68.81$ and $68.85$), the transition stays early, $z_t\simeq3.7$--$3.9$, and Model II no longer sits at the trapping bound: $\beta\simeq4\times10^{-3}$, well above $6\gamma^2\approx10^{-3}$.  The fit still improves on $\Lambda$CDM, by $\Delta\chi^2\le-4.97$ and $\le-4.79$, but with three extra parameters $\Delta{\rm AIC}\le+1.0$ and $\le+1.2$, which no longer distinguishes the models from $\Lambda$CDM, while $\Delta{\rm BIC}\simeq+8$ disfavours them. Once the shapes are paid for, neither model is therefore preferred over $\Lambda$CDM, and because the fixed shapes were chosen with the data in view, the fixed-shape values $\Delta{\rm AIC}=-2.97$ and $-1.65$ should be read as optimistic. Elsewhere in the paper we keep the shapes fixed, as part of each model's definition, and regard Table~\ref{tab:free} as the conservative result.

 \begin{table}[t]
\caption{Posteriors with two shape parameters free, $\gamma$ and $\sigma$ (I) or $\gamma$ and $\lambda$ (II), while $u_*=0.02$ (I) and $\lambda u_*=-1$ (II) stay fixed (medians and $68\%$ intervals; three independent chains per model; free parameters $\omega_b,\omega_c,H_0,\beta,\gamma$ and $\sigma$ or $\lambda$). $\chi^2_{\rm min}$ is an upper bound, from the fixed-shape fit of Table~\ref{tab:fits} for Model I and from the best sample for Model II; $\Delta$ is relative to $\Lambda$CDM ($\chi^2=58.83$, three parameters), with $N=70$ in $\Delta$BIC. The last row gives the fraction of 96 random samples passing (G1)--(G4) and (G7), and of 32 passing (G5).}\label{tab:free}
\begin{ruledtabular}
\begin{tabular}{lcc}
 & Model I ($\gamma$, $\sigma$ free) & Model II ($\gamma$, $\lambda$ free)\\\hline
$\omega_b$ & $0.02239\pm0.00013$ & $0.02238\pm0.00013$\\
$\omega_c$ & $0.1197\pm0.0010$ & $0.1198\pm0.0010$\\
$H_0$ [${\rm km\,s^{-1}Mpc^{-1}}$] & $68.81^{+0.35}_{-0.34}$ & $68.85^{+0.34}_{-0.32}$\\
$10^4\beta$ & $46^{+33}_{-27}$ & $43^{+32}_{-25}$\\
$10^3\gamma$ & $11.9^{+5.4}_{-5.8}$ & $12.6^{+4.9}_{-5.4}$\\
$\sigma$ or $\lambda$ & $0.040\pm0.012$ & $45^{+10}_{-11}$ (prior $\le60$)\\\hline
\multicolumn{3}{l}{\emph{derived}}\\
$z_{\rm rel}$, $z_t$, $z_\dagger$ & $5.8^{+1.8}_{-1.0}$, $3.88^{+1.21}_{-0.55}$, $3.46^{+1.28}_{-0.57}$ & $5.6^{+1.2}_{-1.0}$, $3.73^{+0.58}_{-0.56}$, $3.29^{+0.63}_{-0.47}$\\\hline
$\chi^2_{\rm min}$ ($k$) & $\le53.86$ (6) & $\le54.04$ (6)\\
$\Delta\chi^2$ / $\Delta$AIC / $\Delta$BIC & $\le-4.97$ / $\le+1.0$ / $\le+7.8$ & $\le-4.79$ / $\le+1.2$ / $\le+8.0$\\
max $\hat R$, effective samples & 1.0007, 6000 & 1.0009, 5600\\
requirements passed / (G5) & $98\%$ / $100\%$ & $99\%$ / $100\%$
\end{tabular}
\end{ruledtabular}
\end{table}

We close by collecting the weaknesses of the present analysis. The scalar is a ghost, so the model is at best an effective theory (Sec.~\ref{sec:stability}), and its de Sitter future is approached with a mild super-acceleration (Sec.~\ref{sec:dynamics}). The trap removes the dependence on the initial field only within a basin of width $\simeq0.035\,\Mpl$, so the field must start there, and Model II, unlike Model I, does not absorb velocity kicks far beyond the nucleosynthesis bound. The shape parameters were first chosen with the data in view; with two of the three set free (Table~\ref{tab:free}) the fit and the early transition persist, but AIC no longer prefers either model and BIC disfavours both. The fixed-shape posteriors are therefore conditional on the shapes and, for Model II, on the trapping prior, which binds only when the width is fixed. On the technical side, the full linear perturbations (Appendix~\ref{app:pert}) treat radiation as a fluid after $z=200$ rather than with the photon Boltzmann hierarchy, and the CMB enters the fits only through distance priors: the late ISW effect and CMB lensing are computed or estimated (Sec.~\ref{sec:stability}) but not fitted, and the full Planck likelihood has not been used.

\section{Stability and limitations of the phantom phase}\label{sec:stability}

The scalar has a wrong-sign kinetic term and is therefore a ghost~\cite{Carroll:2003st,Cline:2003gs}. Classically, the sound speeds are healthy ($c_s^2=1$ for the scalar, $0$ for CDM), so there is no gradient instability. Quantum mechanically, the theory can only be an effective description below a low cutoff~\cite{Cline:2003gs}, as discussed for the uncoupled model in Ref.~\cite{Akarsu:2026lva}. The direct coupling to CDM adds decay channels of the vacuum into ghosts and dark-matter particles, through the vertices $m_0\beta b'\,\delta\phi\,\bar\chi\chi/\Mpl$ and $m_0\beta b''\,\delta\phi^2\bar\chi\chi/(2\Mpl^2)$. These are Planck suppressed but enhanced by the dark-matter mass and by the narrow bump ($b'\sim1/\gamma$, $b''\sim1/\gamma^2$), so the bounds of Refs.~\cite{Carroll:2003st,Cline:2003gs} must be re-derived for Eq.~\eqref{eq:mass}. We do not attempt this here. A genuinely stable phase with $w_\phi<-1$ requires a different kinetic structure, for instance kinetic gravity braiding~\cite{Deffayet:2010qz} or a ghost condensate~\cite{Hussain:2022osn}.

In our classical linear analysis the only instability is transient. During the climb after release $V_{\rm eff}''>0$, so long-wavelength fluctuations are briefly tachyonic (Fig.~\ref{fig:bestfit}d). With the full linear equations, metric perturbations included (Appendix~\ref{app:pert}), a field fluctuation grows across this window by a factor $1.7$ (Model I) and $2.4$ (Model II) at $k=3\,a_0H_0$ ($\approx10^{-3}\,h\,{\rm Mpc}^{-1}$), and does not grow for $k\ge10\,a_0H_0$. Neglecting metric perturbations, as in Ref.~\cite{Akarsu:2026lva}, gives nearly the same numbers ($1.7$ and $2.5$). On super-horizon scales the fluctuation is the adiabatic time-shift mode, $\delta u\simeq v\,\delta N$, bounded by the background velocity and fading as the field settles.

In the trapped phase the same fluctuations oscillate and decay, which also erases any primordial scalar isocurvature (Appendix~\ref{app:pert}), and in the final phase the field sits on the dS plateau. The phantom phase itself ($w_\phi<-1$ after $z_\dagger$, with $w_\phi=-1.0005$ and $-1.0035$ today) therefore shows no instability at the background and classical linear level, within the approximations of Appendix~\ref{app:pert} (fluid radiation and adiabatic initial data). This does not address the quantum instability of the ghost discussed above. The total equation of state $w_{\rm eff}$ stays above $-1$ up to the present and falls below it only marginally in the future (Sec.~\ref{sec:dynamics}).

The coupling slope felt by CDM is $d\ln m/d\phi=\beta b'/[(1+\beta b)\Mpl]$. In the trapped phase the field sits where $\Omega_{c0}s\beta b'=-\Omega_V'$, so the slope is $-\Omega_V'/(\Omega_{c0}s)$: about $4\times10^{-5}\,\Mpl^{-1}$ at $z=100$ in Model I, growing as matter dilutes. It peaks at release, at $\beta\max|b'|=0.12$ (I) and $0.02$ (II) in units of $\Mpl^{-1}$. A transient scalar force on CDM therefore acts only between $\zrel$ and $z_t$; it is repulsive, and its effect on growth is small (Sec.~\ref{sec:growth}).

The full linear perturbations (Appendix~\ref{app:pert}) also give the late integrated Sachs--Wolfe effect directly: the Sachs--Wolfe plus late-ISW temperature power at $\ell\le30$ changes by less than $1\%$, at most $0.02$ of the cosmic variance. The acoustic peaks, the early ISW effect and the polarization spectra are not computed. A Limber estimate of CMB lensing, with the linear power of the $\Lambda$CDM twin rescaled by our growth, raises the lensing power by $3$--$5\%$ (I) and $5$--$7\%$ (II) for $10\le L\le400$, relative to $\Lambda$CDM fitted to the same data. The models' own amplitudes are $\sigma_8\Omega_m^{0.25}=0.612$ and $0.620$, $1.1\sigma$ and $1.5\sigma$ above the Planck lensing value $0.589\pm0.020$~\cite{Planck:2018lbu} ($\Lambda$CDM: $0.595$, $0.3\sigma$), and $S_8^{\rm CMBL}=\sigma_8(\Omega_m/0.3)^{0.25}=0.827$ and $0.837$, $0.4\sigma$ and $0.9\sigma$ above ACT DR6 ($0.818\pm0.022$)~\cite{ACT:2023dou} ($\Lambda$CDM: $0.804$). Both lensing amplitudes are inferred within $\Lambda$CDM, so these comparisons are only indicative. Neither enters the fits, and a consistent test needs the lensing likelihoods with a Boltzmann code for the coupled phantom.
 
 \section{Conclusions}\label{sec:conclusions}

We have shown that cold dark matter can hold a phantom scalar in a negative-energy, AdS-like phase and release it once the matter density falls below a threshold set by the Lagrangian. The ingredient is a field-dependent dark-matter mass, which adds the CDM density to the potential felt by the field. Because a phantom climbs its effective potential, a bump in $m(\phi)$ produces a density-supported maximum. When the density drops, this maximum disappears in a saddle-node bifurcation, and the field moves to the de Sitter plateau, crossing first $V=0$ and then $\rho_\phi=0$.  The epoch of the sign switch, which depends on the initial field value when Hubble friction alone holds the field, thus becomes a property of the action, Eq.~\eqref{eq:zrel}.

Two models with different potentials and coupling profiles realize the mechanism. Both pass every theoretical and dynamical requirement we imposed, with the qualification about the far future discussed below, and Model I is in addition robust to velocity kicks far beyond the nucleosynthesis bound, which Model II is not. In both, the transition redshift is insensitive to the initial field within a basin of width $\simeq0.035\,\Mpl$, about seven bump widths, outside which the field is not captured. Fitted to Union3, DESI DR2, cosmic chronometers and Planck distance priors, the models improve on $\Lambda$CDM by $\Delta\chi^2=-4.97$ and $-3.65$ ($\Delta{\rm AIC}=-2.97$ and $-1.65$), independently of the supernova sample. The posteriors place the zero of the potential at $z_t=3.50^{+0.54}_{-0.39}$ and $3.04^{+0.15}_{-0.18}$ and the sign switch of the scalar energy density at $z_\dagger=2.98^{+0.45}_{-0.33}$ and $2.59^{+0.13}_{-0.16}$, with $H_0=68.85\pm0.33$ and $69.15\pm0.31\,{\rm km\,s^{-1}Mpc^{-1}}$, against $68.39\pm0.30$ for $\Lambda$CDM. It is the negative dark-energy phase at $z\gtrsim3$ that lets a Planck-like $\omega_c\simeq0.120$ coexist with the DESI distances, while a late switch at $z_t\approx2$, as a SH0ES-like $H_0$ would need, is strongly disfavoured.

The coupling also shapes the growth of structure. The fifth force between dark-matter particles is repulsive and transient, lowering $G_{\rm eff}$ by at most $3\%$ near $z\approx5$, but the background effect dominates: both models raise $\sigma_8$, to $0.826$ and $0.837$, against $0.803$ for $\Lambda$CDM fitted to the same data. This is compatible with redshift-space distortions and with KiDS-Legacy, but not with a low $S_8$: the models lie $3.3\sigma$ and $4.1\sigma$ above the DES Y6 3$\times$2pt value, and their CMB-lensing amplitudes lie $1.1$--$1.5\sigma$ above the Planck measurement and within $0.9\sigma$ of ACT DR6, both inferred within $\Lambda$CDM. The full linear perturbations confirm the quasi-static growth to $0.3\%$ and change the Sachs--Wolfe plus late-ISW temperature power at $\ell\le30$ by less than $1\%$. In phase space there is no AdS fixed point: the trapped phase is a stable focus of the field subsystem, followed adiabatically, release is the fold at which this branch ends, and the de Sitter point attracts the physical trajectories.

These results define what the mechanism does and does not achieve. It does not resolve the Hubble tension: the data place the switch earlier than the $z_t\approx2$ required for $H_0\approx73\,{\rm km\,s^{-1}Mpc^{-1}}$, and the gain over $\Lambda$CDM comes from reconciling the DESI DR2 distances with the CMB. Nor does it ease the $S_8$ tension; in this it differs from the later, abrupt switch of $\Lambda_s$CDM, whose growth history has been found to help with $S_8$~\cite{Akarsu:2023mfb,Akarsu:2025ijk}. What it provides is a physical realization of an early AdS-like to dS transition whose timing is predicted by the coupling and does not depend on the initial field within the trap basin. The statistical preference is modest and should be read as a hint rather than as evidence. With two of the three shape parameters free, the fit and the early transition persist ($\Delta\chi^2\le-4.8$),  but $\Delta{\rm AIC}\simeq+1$ and $\Delta{\rm BIC}\simeq+8$, so AIC does not prefer either model over $\Lambda$CDM and BIC disfavours both.

Several limitations remain (Sec.~\ref{sec:stability}). The scalar is a ghost, so the model can only be an effective description below a low cutoff, and the coupling to dark matter opens vacuum-decay channels that are Planck suppressed but enhanced by the dark-matter mass and by the narrowness of the bump. The de Sitter future is approached with a mild super-acceleration, $\dot H/H^2\le2.5\times10^{-4}$ in Model II and negligible in Model I. The CMB, moreover, enters our fits only through distance priors. The limitations of the present analysis naturally motivate several directions for future investigation. A self-consistent Einstein--Boltzmann treatment of the coupled phantom scenario, together with the full Planck, ACT, and SPT likelihoods, would enable a more rigorous assessment of the preferred physical dark-matter density, the CMB anisotropy spectra, the lensing amplitude, and the growth of cosmological perturbations. From a theoretical perspective, it would be particularly interesting to investigate whether the density-supported trapping and release mechanism can be realized within theories possessing a healthy kinetic sector, such as kinetic gravity braiding~\cite{Deffayet:2010qz}, thereby avoiding the intrinsic ghost instability of the phantom field. Furthermore, the phenomenologically motivated functional forms of the potential and the dark-matter mass coupling, whose parameters are constrained within the adopted priors (Table~\ref{tab:free}), should ultimately be connected to a microscopic description of the interacting dark sector. Observationally, the predicted early sign transition of the dark-energy density and the associated enhancement of $\sigma_8$ provide distinctive signatures that can be tested through increasingly precise high-redshift BAO measurements, particularly at $z>2$, full-shape galaxy clustering, and CMB lensing observations.

Although the proposed scenarios neither resolve the existing cosmological tensions nor establish a statistically compelling alternative to $\Lambda$CDM, their principal achievement lies in providing a Lagrangian-based dynamical mechanism in which the transition from an AdS-like to a dS regime is governed by the dilution of dark matter rather than by a finely selected initial scalar-field value within the capture basin. The realization of this mechanism through two distinct potential and coupling profiles demonstrates its applicability beyond a particular functional choice. More broadly, the present investigation offers a physically motivated framework for understanding the interplay between dark-sector interactions, the dynamical evolution of vacuum-like energy, and the emergence of late-time cosmic acceleration, while opening new avenues for constructing theoretically stable and observationally viable sign-changing dark-energy cosmologies.
\vspace{2cm} 

\paragraph*{Data Availability Statement}
This work uses only publicly available data. The Union3 binned distance moduli and their covariance~\cite{Rubin:2023jdq} are taken from the Union3/UNITY1.5 release (\url{https://github.com/rubind/union3_release}). The DESI DR2 BAO measurements and their covariance are given in Ref.~\cite{DESI:2025zgx} and distributed with the BAO likelihoods of the Cobaya sampler (\url{https://github.com/CobayaSampler/bao_data}). The Pantheon+ sample~\cite{Scolnic:2021amr,Brout:2022vxf} and the DES five-year sample recalibrated with Dovekie~\cite{DES:2024jxu,DES:2025sig}, used in the robustness test, are available from \url{https://github.com/PantheonPlusSH0ES/DataRelease} and \url{https://github.com/des-science/DES-SN5YR}. The cosmic-chronometer $H(z)$ values are those compiled in Ref.~\cite{Moresco:2022phi}, from the original measurements cited there, with the systematic covariance of Ref.~\cite{Moresco:2020fbm} (\url{https://gitlab.com/mmoresco/CCcovariance}). The CMB distance priors are those of Ref.~\cite{Chen:2018dbv}, derived from the Planck 2018 results~\cite{Planck:2018vyg} (Planck Legacy Archive, \url{https://pla.esac.esa.int}). The growth-rate data are the SDSS DR16 $f\sigma_8$ values~\cite{eBOSS:2020yzd}, and the weak-lensing and CMB-lensing amplitudes used for comparison are those of Refs.~\cite{DES:2021wwk,DES:2026fyc,KiDS:2020suj,Wright:2025xka,Planck:2018lbu,ACT:2023dou}. Linear power spectra were computed with CAMB~\cite{Lewis:1999bs}, posteriors were sampled with emcee~\cite{Foreman-Mackey:2012any} and analysed with GetDist~\cite{Lewis:2019xzd}. 

\vspace{1em}
\paragraph*{Use of Artificial Intelligence}
The author used ChatGPT (OpenAI) to assist with language editing, \LaTeX{} formatting and the preparation of some figures. The author takes full responsibility for the analysis, interpretation and final text.

\appendix

\section{The Hubble-friction problem and code validation}\label{app:validation}

Without the coupling, $\beta=0$, nothing but Hubble friction keeps the field in the AdS-like phase, and Eq.~\eqref{eq:kgfrw} reduces to $\ddot\phi+3H\dot\phi=V_{,\phi}$. The friction term acts on the velocity of the field and not on its position. It slows the field down, but it provides neither an equilibrium at which the field could rest nor a restoring force that would bring different starting values together. The field stays almost frozen wherever it starts, as long as $|V_{,\phi\phi}|\ll H^2$, and it moves once $H^2$ has fallen to the curvature of the potential at that place. The epoch of the switch is then a record of the initial value. This is the Hubble-friction problem of Sec.~\ref{sec:intro}. It belongs to the way the field is held and not to a particular potential, and both models of Sec.~\ref{sec:models} have it when $\beta=0$ (circles in Fig.~\ref{fig:ic}).

To measure the effect, and to validate our code at the same time, we take a hyperbolic-tangent step, $V=\Lambda\tanh[\nu(\tilde\phi-\tilde\phi_c)]$ with $\tilde\phi=\phi/\Mpl$, for which reference results are available. We follow the set-up of Appendix~A of Ref.~\cite{Akarsu:2025gwi}: $\Omega_mh^2=0.14314$, integration from $z_*=1090$ with $\tilde\phi_{\rm in}=\tilde\phi'_{\rm in}=0$, and $\tilde\phi_c$, the distance between the starting point and the step, fixed by $D_M(z_*)=13869.57$~Mpc. Table~\ref{tab:valid} compares the results for $\nu=100$. For $\nu=10$ and $1000$ all entries agree as well, $z_t$ within $0.9\%$ and $\tilde\phi_c$ within $2\%$, including the cases with no solution ($H_0\le68$ for $\nu=10$, and $H_0=67$ for $\nu=100$ and $1000$). For the benchmark $H_0=73.04$ we find $\tilde\phi_c=0.03418$ (reference value $0.03419$), $z_t=2.123$ ($2.12$), $z_\dagger=1.792$ ($1.79$) and $d\tilde\phi/dz|_0=-0.0963$ ($-0.0966$).

We now keep the potential of this benchmark fixed and change only the initial data. The field starts on the lower plateau, where the slope of the potential grows as $e^{2\nu(\tilde\phi-\tilde\phi_c)}$. In the matter era, where $H^2\propto(1+z)^3$, a shift of the starting value can then be absorbed into a rescaling of $(1+z)^3$, so that
\begin{equation}
(1+z_t)^3\propto e^{2\nu\tilde\phi_{\rm in}}.\label{eq:friction}
\end{equation}
The transition redshift is exponentially sensitive to the initial field: for $\nu=100$, a shift of only $0.005\,\Mpl$ changes $1+z_t$ by a factor $e^{1/3}\simeq1.4$. The numerical solutions confirm this. Starting the field displaced by $-0.010$, $-0.005$ or $+0.005$ gives $z_t=0.72$, $1.28$ or $3.33$, against $0.60$, $1.24$ and $3.36$ from Eq.~\eqref{eq:friction}; the difference grows at low redshift, where matter no longer dominates. Friction does not remove the effect of an initial velocity either. It damps the velocity, but the field keeps the displacement accumulated in the meantime, $\simeq\pm0.007\,\Mpl$ for $d\tilde\phi/dN=\pm0.01$ at $z_*$, which gives $z_t=3.95$ or $1.02$. In these tests $D_M(z_*)$ moves by up to $1283$~Mpc.

As long as friction alone holds the field, the potential therefore does not fix the epoch of the switch; the initial value has to be specified as well. The coupling to dark matter removes this dependence by replacing friction with a restoring force. For $m_{\rm eff}^2\gg H^2$ the field sits at a density-dependent maximum of $V_{\rm eff}$, its starting value is forgotten within the trap basin (Sec.~\ref{sec:dynamics}), and the release epoch follows from the parameters of the action, Eq.~\eqref{eq:zrel}.

\begin{table}[htb]
\caption{Validation of our code with $\beta=0$ against Table~I of Ref.~\cite{Akarsu:2025gwi} ($\nu=100$).}\label{tab:valid}
\begin{ruledtabular}
\begin{tabular}{ccccccc}
$H_0$ & \multicolumn{2}{c}{$\tilde\phi_c$} & \multicolumn{2}{c}{$z_t$} & \multicolumn{2}{c}{$z_\dagger$}\\
 & Ref. & here & Ref. & here & Ref. & here\\\hline
75 & 0.0356 & 0.03559 & 1.919 & 1.920 & 1.609 & 1.610\\
73 & 0.0342 & 0.03414 & 2.127 & 2.129 & 1.796 & 1.797\\
71 & 0.0321 & 0.03212 & 2.476 & 2.479 & 2.109 & 2.112\\
69 & 0.0287 & 0.02863 & 3.251 & 3.258 & 2.807 & 2.813\\
68 & 0.0250 & 0.02492 & 4.347 & 4.370 & 3.791 & 3.812
\end{tabular}
\end{ruledtabular}
\end{table}

 \section{Choices behind the two models}\label{app:design}

The models of Sec.~\ref{sec:models} are the outcome of a series of tests, in which several simpler options failed.

The most symmetric choice, a bump $b$ centred at the bottom of a reflection-symmetric well, makes the centre an exact solution. Escape then needs a seed displacement, the escape time depends logarithmically on that seed, and the sign of $u$ after escape is set by the phase of the trapped oscillation. In a test with $\Omega_{m0}=0.3$, seeds of $10^{-3}$ and $10^{-6}$ gave $z_t=0.82$ and $0.46$, and moving the nominal release threshold from $z=5$ to $z=2$ changed nothing ($z_t\approx0.44$). In an inhomogeneous universe the random sign would produce domain walls.

Wide, shallow wells fail for a different reason. If the bare tachyonic rate of the phantom at the bottom of the well stays below $H$ until late times, it is Hubble friction, not dark matter, that holds the field. For $V=V_\Lambda(1-2e^{-u^2})$ and seeds up to $10^{-3}$, the field does not escape before the universe recollapses at $z\approx0.33$, the redshift at which matter plus the negative vacuum energy vanishes~\cite{Akarsu:2025gwi}. The coupling matters only if $m_{\rm eff}^2\gg H^2$, Eq.~\eqref{eq:trapstrength}.

Imposing the initial data today is not an option either. Sampling $(u_0,v_0)$ at $z=0$ and integrating backwards is ill-conditioned for a phantom: in our tests a relative change of $10^{-6}$ in $v_0$ changed $v$ at $z_*$ by a factor of order $5\times10^3$, and a change of $1\%$ produced a kinetic singularity near $z\approx370$. We therefore always integrate forward from the trapped state.

Couplings that are concave in $n$ lead to an instability. If an interaction energy density $F(n,\phi)$ is added to $mn$, the CDM-plus-interaction fluid has $c_s^2=nF_{,nn}/(m+F_{,n})$, which is negative wherever $F$ is concave in $n$. For $F\propto n^q$ this gives $c_s^2=q(q-1)F/(mn+qF)<0$ for $0<q<1$, and a saturating dependence $F=-A\,y/(1+y^2)$ with $A>0$ and $y=n/n_*$ gives $c_s^2<0$ for $y>\sqrt3$. This is the adiabatic instability known from strongly coupled dark matter~\cite{Bean:2007ny}. The linear coupling of Eq.~\eqref{eq:action} ($q=1$) avoids it.

Finally, a canonical field does not work smoothly. With a positive kinetic term, a minimally coupled field cannot evolve from negative to positive energy density~\cite{Akarsu:2025gwi}. A coupling to matter can force the crossing, but in the case we examined it came with a large kinetic burst, with $\rho_\phi$ overshooting to about three times its final value and $w_{\rm eff}>0$ near $z\approx1$. The phantom crossing, by contrast, is smooth.

 \section{Dynamical-systems analysis of trapping and release}\label{app:dsa}

We use the variables $X=(u,v,\Omega_c,\Omega_b,\eta)$, where $\Omega_c=\rho_c/(3H^2\Mpl^2)$ is the coupled CDM with its field-dependent mass, $\Omega_b$ collects baryons and neutrinos, and $\eta=\Omega_\Lambda/E^2$. Equations~\eqref{eq:friedmann}--\eqref{eq:vprime} then become
\begin{align}
u'&=v,\nonumber\\
v'&=-(3+\ell)\,v+3\big[\eta\,\hat V'(u)+\Omega_c\,\tilde\alpha(u)\big],\label{eq:dsa1}\\
\Omega_c'&=\Omega_c\,(-3-2\ell+\tilde\alpha v),\nonumber\\
\Omega_b'&=\Omega_b\,(-3-2\ell),\qquad \eta'=-2\ell\,\eta,\label{eq:dsa2}
\end{align}
with $\hat V=\Omega_V/\Omega_\Lambda$, $\tilde\alpha=\beta b'/(1+\beta b)$, $\ell=v^2/2-\tfrac32(\Omega_c+\Omega_b+\tfrac43\Omega_r)$, and $\Omega_r=1+v^2/6-\Omega_c-\Omega_b-\eta\hat V(u)$ from the Friedmann constraint. The physical region has $\Omega_{c},\Omega_b,\Omega_r\ge0$ and $\eta>0$. Because the phantom kinetic energy enters the constraint with a negative sign, $v$ is not bounded in these variables and the phase space is not compact; a compact description is given below. Scalar--fluid systems of this kind are analysed in Refs.~\cite{Chatterjee:2021ijw,Bhattacharya:2022wzu,Hussain:2022osn,Chatterjee:2022uyw,Chatterjee:2024duy}, and curvature--matter couplings in Refs.~\cite{Hussain:2023kwk,Chatterjee:2023oqo,Chatterjee:2023ais}.

All critical points have $v=0$. A critical point with matter or radiation requires $\eta=0$, since $\eta'=-2\ell\eta$ and $\ell\neq0$ there, and then $v'=0$ requires $\Omega_c\tilde\alpha(u)=0$; one without matter or radiation requires $\hat V'(u)=0$ and $\eta=1/\hat V>0$. Table~\ref{tab:dsa} lists all critical points of the chart $X$, with the eigenvalues of the Jacobian computed numerically at the best fits. The radiation line R exists for any $u$, which is frozen by Hubble friction. The trapped matter era $M_*$ sits at the bump centre, $u=u_*$, and in the field plane its eigenvalues are
\begin{equation*}
\lambda=-\tfrac34\pm i\sqrt{\mu^2-\tfrac{9}{16}},\qquad \mu^2=\frac{3c_b\beta f_c}{(1+\beta)\gamma^2},
\end{equation*}
with $f_c$ the CDM fraction of the matter. This gives $-0.75\pm9.84i$ (I) and $-0.75\pm5.45i$ (II), in agreement with Eq.~\eqref{eq:trapstrength}. $M_*$ is a saddle: it attracts in the field plane and along radiation, and is unstable only along $\eta$, the direction in which dark energy grows. The untrapped matter era $M_\infty$ has the field far from the bump. Without dark matter the scalar is unsourced, so the baryon-only matter era $M_b$ ($\Omega_c=0$, $\Omega_b=1$) is a line of equilibria for any $u$, with eigenvalues $0,0,-\tfrac32,-1,+3$; it lies in the invariant surface $\Omega_c=0$, which trajectories with dark matter never reach. The non-hyperbolic de Sitter point lies on the plateau, $u\to+\infty$ (and also $u\to-\infty$ for Model I).

There is no AdS-like critical point in this chart. In Model I, $\hat V'=0$ at finite $u$ only at the bottom of the well, where $\hat V=\delta<0$ would require $\eta<0$; in Model II, $\hat V'>0$ everywhere. The AdS-like phase is therefore transient and organized by $M_*$, and physical histories run R $\to M_*\to$ dS, leaving $M_*$ along its single unstable direction.

The chart $X$ is normalized by $H$ and therefore covers only expanding solutions. In the variables introduced below $v^2=6\hat x^2/\hat h^2$, so $v$ diverges where $H\to0$, at a turnaround, even though the field velocity stays finite. To include such configurations and the points at infinity, we normalize instead by the positive-definite sum
\begin{equation*}
3\Mpl^2D^2\equiv\rho_c+\rho_b+\rho_r+\tfrac12\dot\phi^2+\rho_\Lambda,
\end{equation*}
where $\rho_\Lambda=3\Mpl^2H_0^2\Omega_\Lambda$ is the constant dS level, so that $V=\rho_\Lambda\hat V(u)$ with $|\hat V|\le1$ for $\delta=-1$ (for other $\delta$, $\rho_\Lambda$ is multiplied by $\max(1,|\delta|)$). Unlike a normalization by $|V|$, this one is smooth where $V$ changes sign. The variables $\hat\Omega_i=\rho_i/(3\Mpl^2D^2)$ ($i=c,b,r$), $\hat x=\dot\phi/(\sqrt6\,\Mpl D)$, $\hat\lambda=\rho_\Lambda/(3\Mpl^2D^2)$, $\hat h=H/D$ and  $U=u/(u^2+\Sigma^2)^{1/2}$, with $\Sigma=\sigma$ (I) or $1/\lambda$ (II), obey $\hat\Omega_c+\hat\Omega_b+\hat\Omega_r+\hat x^2+\hat\lambda=1$ and $\hat h^2=\hat\Omega_c+\hat\Omega_b+\hat\Omega_r-\hat x^2+\hat\lambda\hat V$, so they lie in a compact set with $\hat h\in[-1,1]$. With $d\tau=D\,dt$, primes now denoting $d/d\tau$, $\hat\Omega_m=\hat\Omega_c+\hat\Omega_b$ and
\begin{equation*}
\varepsilon\equiv\frac{\dot D}{D^2}=-\hat h\big(\tfrac32\hat\Omega_m+2\hat\Omega_r+3\hat x^2\big)+\sqrt{\tfrac32}\,\hat x\,\big(\hat\lambda\hat V'+2\tilde\alpha\hat\Omega_c\big),
\end{equation*}
the equations are
\begin{align}
\hat\Omega_c'&=\hat\Omega_c\big(-3\hat h+\sqrt6\,\tilde\alpha\hat x-2\varepsilon\big),\qquad \hat\Omega_b'=\hat\Omega_b(-3\hat h-2\varepsilon),\nonumber\\
\hat\Omega_r'&=\hat\Omega_r(-4\hat h-2\varepsilon),\qquad \hat\lambda'=-2\varepsilon\hat\lambda,\qquad U'=\sqrt6\,\hat x\,(1-U^2)^{3/2}/\Sigma,\nonumber\\
\hat x'&=\sqrt{\tfrac32}\,\big(\hat\lambda\hat V'+\tilde\alpha\hat\Omega_c\big)-(3\hat h+\varepsilon)\,\hat x,\qquad \hat h'=-\tfrac32\hat\Omega_m-2\hat\Omega_r+3\hat x^2-\varepsilon \hat h,\label{eq:dsacompact}
\end{align}
with $\hat V'=d\hat V/du$ and $\tilde\alpha$ as above. Both $\hat V'$ and $\tilde\alpha$ decay as $(1-U^2)^{3/2}$ or faster at $U=\pm1$, so the system is continuously differentiable on the closed set. Along both best-fit histories Eqs.~\eqref{eq:dsacompact} reproduce the solutions of Sec.~\ref{sec:dynamics} to better than $10^{-6}$, with the constraints satisfied to $10^{-15}$. Along these histories $\hat h\ge0.97$ and $|\hat x|\le0.17$, and the trajectories run from $(\hat\Omega_r,\hat\Omega_m)\simeq(0.47,0.53)$ at $z=3000$ to the dS point $(\hat x,\hat\lambda,\hat h)\to(0,1,1)$.

On the expanding branch, $\hat h>0$, the equilibria of Eqs.~\eqref{eq:dsacompact} are those of Table~\ref{tab:dsa}; since $d/d\tau=\hat h\,d/dN$, their eigenvalues are rescaled by the positive factor $\hat h$ and their types are unchanged. The equations are invariant under $(\tau,\hat h,\hat x)\to(-\tau,-\hat h,-\hat x)$, so the contracting branch, $\hat h<0$, contains time-reversed copies of all of them, with eigenvalues of opposite sign. On the turnaround surface $\hat h=0$ an equilibrium needs $U'=0$, that is $\hat x=0$ or $U=\pm1$. For $\hat x=0$, $\hat h'=0$ forces $\hat\Omega_m=\hat\Omega_r=0$, hence $\hat\lambda=1$, and $\hat h=0$ and $\hat x'=0$ then require $\hat V=\hat V'=0$ at the same $u$, which never happens in either model. At $U=\pm1$, where $\hat V'=\tilde\alpha=\varepsilon=0$, the conditions $\hat h=\hat h'=0$ can be met only on a plateau with negative potential. Model I has none, since both its plateaus are at $\hat V=1$. In Model II, at $U=-1$, where $\hat V\to\delta=-1$, they give a two-parameter family of static configurations,
\begin{equation*}
S:\quad \hat\Omega_m+\hat\Omega_r=\tfrac12,\qquad \hat x^2=\tfrac12\hat\Omega_m+\tfrac23\hat\Omega_r,\qquad \hat\lambda=\tfrac12-\hat x^2,
\end{equation*}
in which matter and radiation are balanced by the negative plateau and the phantom kinetic energy. In the chart $X$, $S$ lies at $|v|\to\infty$. Its eigenvalues are $\pm i\,(9/4-\hat\Omega_r/2)^{1/2}$ and three zeros, so $S$ is non-hyperbolic, a centre at linear order.

There is therefore no AdS-like equilibrium on the expanding branch, and the only equilibria at an AdS-like plateau are the turnaround configurations $S$ of Model II. We restrict the global statements of this appendix to the expanding branch, which contains every history considered in this paper: along both best fits $\hat h\ge0.97$ and the field moves towards $U=+1$, away from $S$. A history reaches $\hat h=0$ only if the negative potential overcomes matter and radiation and the universe recollapses, as for the wide wells of Appendix~\ref{app:design}.

\begin{table}[t]
\caption{Critical points of Eqs.~\eqref{eq:dsa1}--\eqref{eq:dsa2} ($v=0$), i.e.\ on the expanding branch. Eigenvalues are computed numerically at the best fits. The zero at R and the zero at $M_*$ belong to lines of equilibria (the field value, and the baryon fraction); at $M_b$ the zeros belong to the field value and to the dark-matter direction, normal to the invariant surface $\Omega_c=0$. The boundary $H=0$ and the contracting branch are discussed in the text.}\label{tab:dsa}
\begin{ruledtabular}
\begin{tabular}{lll}
Point & Location & Eigenvalues \\\hline
R & $\Omega_r=1$, any $u$ & $0,\,-1,\,+1,\,+1,\,+4$\\
$M_*$ & $u=u_*$, $\Omega_c+\Omega_b=1$ & $-\tfrac34\pm i\sqrt{\mu^2-\tfrac9{16}},\,-1,\,0,\,+3$\\
$M_\infty$ & $u\to\pm\infty$, $\Omega_c+\Omega_b=1$ & $0,\,0,\,-\tfrac32,\,-1,\,+3$\\
$M_b$ & $\Omega_c=0$, $\Omega_b=1$, any $u$ & $0,\,0,\,-\tfrac32,\,-1,\,+3$\\
dS & $u\to+\infty$, $\eta=1/\hat V$ & $0,\,-3,\,-3,\,-3,\,-4$
\end{tabular}
\end{ruledtabular}
\end{table}

\begin{figure}[t]
\includegraphics[width=0.85\textwidth]{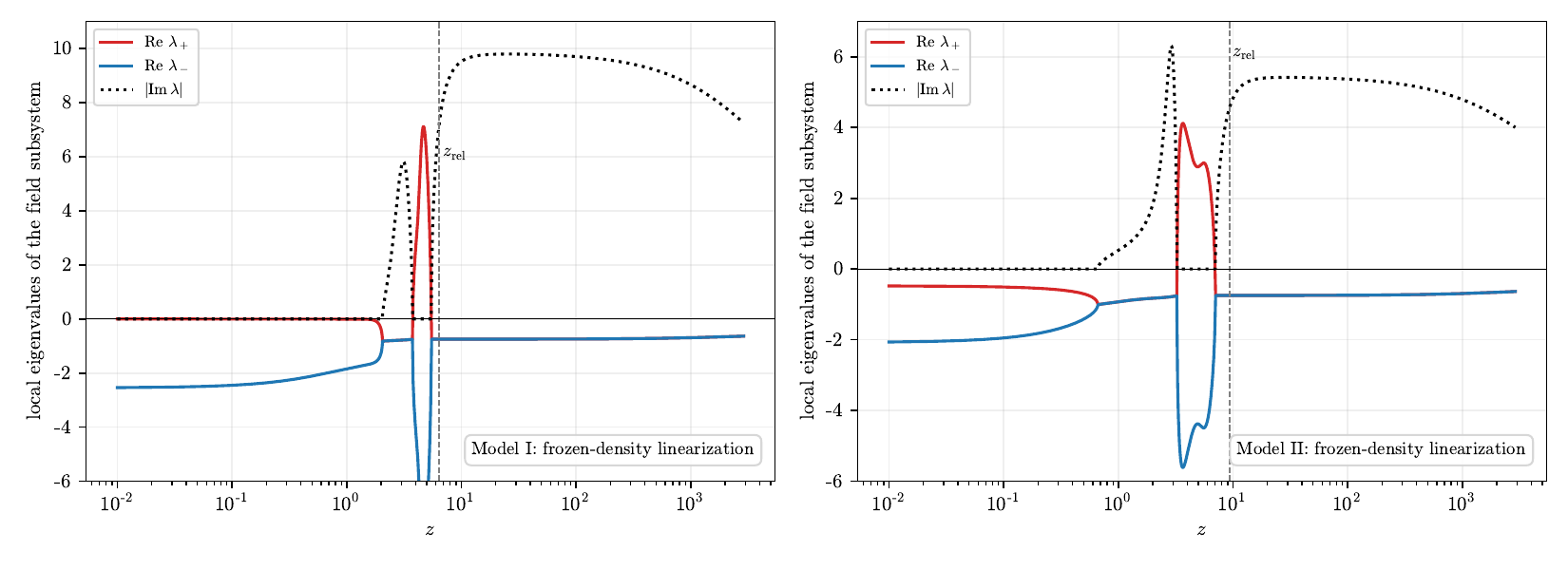}
\caption{Local eigenvalues of the field subsystem with the matter density frozen, along the best-fit histories. Before release (dashed line) they form a complex pair with real part $-(3+\ell)/2$ and frequency $\mu=m_{\rm eff}/H\gg1$, i.e.\ damped oscillation about the moving maximum of $V_{\rm eff}$. After the fold one eigenvalue becomes real and positive for a short time (the climb), and at late times one eigenvalue tends to zero (the dS plateau).}\label{fig:dsa}
\end{figure}

For $\eta>0$ the trap point moves. With the density frozen, the field subsystem has equilibria on the critical manifold
\begin{equation*}
C_0=\{v=0,\ \eta\hat V'(u)+\Omega_c\tilde\alpha(u)=0\},
\end{equation*}
i.e.\ where $\partial_uV_{\rm eff}=0$. Figure~\ref{fig:dsa} shows its local eigenvalues along the histories. On the branch $\partial_u^2V_{\rm eff}<0$ they are a complex pair with real part $-(3+\ell)/2$ and imaginary part close to $\mu=m_{\rm eff}/H$, with $\epsilon_{\rm ad}\equiv H/m_{\rm eff}\approx0.10$ (I) and $0.18$ (II). The field therefore oscillates about the moving maximum, and the oscillations decay at least as $e^{-(3+\ell)N/2}$, i.e.\ as $a^{-3/4}$ in the matter era. Because the damping rate is of order one while the frequency is of order $1/\epsilon_{\rm ad}$, this is adiabatic tracking of a weakly damped oscillator, not a normally hyperbolic slow manifold in the strict sense. Between $z=3000$ and release, displacements shrink by about two orders of magnitude, which is why $z_t$ does not depend on the initial field (Fig.~\ref{fig:ic}).

The attracting branch ends at a fold, where $\partial_uV_{\rm eff}=\partial_u^2V_{\rm eff}=0$. Solving these two conditions along the best-fit backgrounds gives $z_F=6.44$ (I) and $9.33$ (II), the release redshifts of Sec.~\ref{sec:dynamics}. Equation~\eqref{eq:zrel} is the leading-order solution, which assumes $\Omega_V'$ constant across the bump and gives $6.45$ and $9.34$. Beyond the fold the field subsystem has no nearby equilibrium. The field leaves, and one local eigenvalue becomes real and positive, up to $\approx7$ (I) and $\approx4$ (II), for a few tenths of an e-fold; this is the tachyonic window of Sec.~\ref{sec:stability}. The field then decelerates on the upper part of the potential and reaches the plateau.

At the dS point the zero eigenvalue belongs to $u$. On the centre manifold ($\Omega_{c,b,r}\to0$, $\eta\to1/\hat V$, $v\simeq\hat V'/\hat V$) the reduced flow is $u'=\hat V'(u)/\hat V(u)>0$, so the field always moves towards the plateau and the dS point attracts the physical trajectories from one side. We denote by $u_s$ the value of the field at the start of this reduced flow and by $\Delta N$ the number of e-folds since then. In Model I the field is not frozen but creeps outwards: $u'\simeq(2u/\sigma^2)\,e^{-u^2/2\sigma^2}$, so $e^{u^2/2\sigma^2}$ grows linearly in $N$ and, asymptotically, $u\simeq\sigma\,[2\ln(2u^2\Delta N/\sigma^4)]^{1/2}$, $v\simeq\sigma^2/(u\,\Delta N)$ and $1+w_\phi\propto-1/(\Delta N^2\ln\Delta N)$. This regime is reached only for $\Delta N\gtrsim\sigma^4e^{u_s^2/2\sigma^2}/(2u_s^2)\approx7\times10^6$; until then $v\simeq10^{-9}$ is nearly constant and $u$ changes by $10^{-8}$ over ten e-folds, as the full solution confirms. In Model II, $u^4\simeq u_s^4+4\Delta N/\lambda^2$, which the full solution follows to $1\%$, and $1+w_\phi\simeq-v^2/3\propto N^{-3/2}$. Because $v$ decays only as a power law while $\Omega_m\propto e^{-3N}$, $\ell=v^2/2-\tfrac32\Omega_m$ eventually becomes positive. The approach to de Sitter is therefore mildly super-accelerating (Sec.~\ref{sec:dynamics}), but $\ell$ then decays as $N^{-3/2}$ (Model II) or $1/(N^2\ln N)$ (Model I), which is integrable, so $H$ tends to a constant.

 \section{Full linear perturbations beyond the quasi-static limit}\label{app:pert}
\begin{figure}[h]
\includegraphics[width=0.9\textwidth]{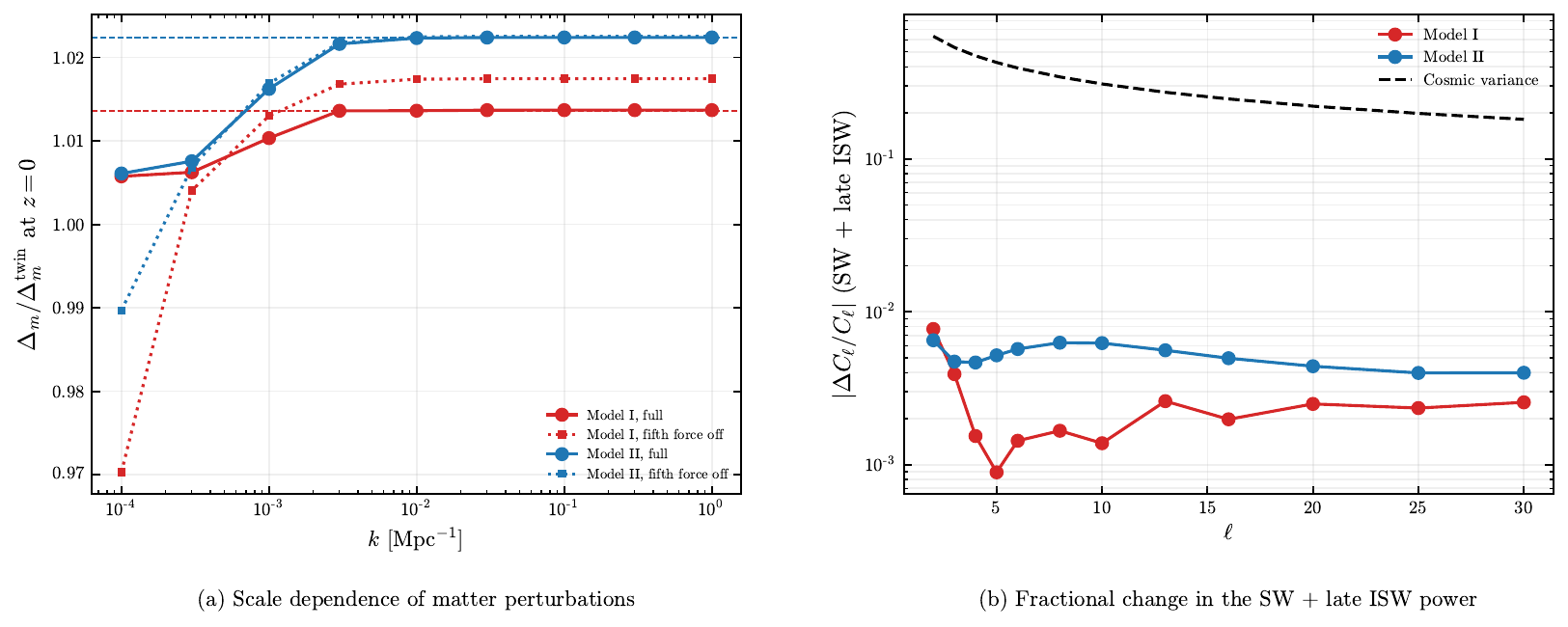}
\caption{Full linear perturbations. (a) Comoving matter density contrast at $z=0$ relative to the $\Lambda$CDM twin, against $k$; dashed lines are the quasi-static values, and the dotted curves switch the fifth force off (meaningful only on sub-horizon scales). (b) Change of the large-angle temperature power (SW plus late ISW) relative to the $\Lambda$CDM fit, against cosmic variance.}\label{fig:pert}
\end{figure}

We use the conformal Newtonian gauge, $ds^2=a^2[-(1+2\Psi)d\tau^2+(1-2\Phi)d\mathbf x^2]$, with $\Psi=\Phi$ since we neglect the anisotropic stress of the neutrinos. The variables are the CDM number contrast $\delta_n$ and velocity divergence $\theta_c$, baryons and massive neutrinos ($\delta_b,\theta_b$), radiation ($\delta_r,\theta_r$), and the scalar $\delta u=\delta\phi/\Mpl$. Primes on perturbations and on background quantities of time are $d/dN$, while those on $\Omega_V$ and $b$ are $u$-derivatives, as in Sec.~\ref{sec:action}; $k$ and $\theta$ are in units of $H_0$, and $\tilde\rho$ in units of $3H_0^2\Mpl^2$. The equations are
\begin{align}
\delta_n'&=-\frac{\theta_c}{aE}+3\Phi',\nonumber\\
\theta_c'&=-(1+\tilde\alpha v)\,\theta_c+\frac{k^2}{aE}\,(\Phi+\tilde\alpha\,\delta u),\nonumber\\
\delta_b'&=-\frac{\theta_b}{aE}+3\Phi',\qquad \theta_b'=-\theta_b+\frac{k^2}{aE}\,\Phi,\nonumber\\
\delta_r'&=-\frac{4\theta_r}{3aE}+4\Phi',\qquad \theta_r'=\frac{k^2}{aE}\Big(\frac{\delta_r}{4}+\Phi\Big),\label{eq:pert1}\\
\Phi'&=-\Phi+\frac{3a}{2k^2E}\Big[\tilde\rho_c\theta_c+\tilde\rho_b\theta_b+\tfrac43\tilde\rho_r\theta_r\Big]-\frac{v\,\delta u}{2},\nonumber\\
\delta u''&=-(3+\ell)\,\delta u'-\frac{k^2}{a^2E^2}\,\delta u+4v\Phi'\nonumber\\
&\quad+\frac{3}{E^2}\Big[(\Omega_V''+\Omega_{c0}s\beta b'')\,\delta u+\Omega_{c0}s\beta b'\,\delta_n\Big]\nonumber\\
&\quad+\frac{6\Phi}{E^2}\,(\Omega_V'+\Omega_{c0}s\beta b'),\nonumber
\end{align}
with $\delta_c=\delta_n+\tilde\alpha\,\delta u$. The last term of the $\Phi'$ equation is the phantom momentum density, which has the opposite sign to that of a canonical field. In the quasi-static limit Eqs.~\eqref{eq:pert1} reduce to Eqs.~\eqref{eq:growthc} and~\eqref{eq:growthb}.

The energy constraint,
\begin{align}
k^2\Phi+3a^2E^2(\Phi'+\Phi)&=-\tfrac32a^2\,\delta\tilde\rho,\nonumber\\
\delta\tilde\rho&=\tilde\rho_c(\delta_n+\tilde\alpha\,\delta u)+\tilde\rho_b\delta_b+\tilde\rho_r\delta_r\nonumber\\
&\quad+\Omega_V'\,\delta u-\tfrac{E^2}{3}\,(v\,\delta u'-v^2\Phi),\label{eq:pert00}
\end{align}
is not imposed during the evolution. With constraint-satisfying initial data it holds to $10^{-11}$--$10^{-15}$ along both histories, which tests every coupling term. The initial data are set at $z=200$: the matter-era growing mode for $(\delta,\theta)$, $\Phi$ from the constraints, adiabatic radiation, and $\delta u=0$, since the trapped field has $\phi'\simeq0$. Radiation perturbations are dropped for $k>0.05\,{\rm Mpc}^{-1}$, where they do not gravitate appreciably (constraint residual $3\times10^{-5}$). Each model is compared with its $\Lambda$CDM twin (same $\omega_b$, $\omega_c$, $h$) evolved from identical initial data, and the twin's CAMB spectrum sets the amplitude.

\begin{table}[t]
\caption{Full linear perturbations compared with the quasi-static (QS) results of Sec.~\ref{sec:growth}, at the best fits. $\Delta_m$ is the comoving matter density contrast. The window growth is that of a scalar fluctuation across the release, at $k=3$ and $10\,a_0H_0$; the last row compares the large-angle temperature power (SW plus late ISW, $\ell\le30$) with the $\Lambda$CDM fit.}\label{tab:pert}
\begin{ruledtabular}
\begin{tabular}{lcc}
 & Model I & Model II\\\hline
$\sigma_8$ full / QS & 0.8259 / 0.8257 & 0.8367 / 0.8366\\
$f\sigma_8(0)$ full / QS & 0.425 / 0.424 & 0.430 / 0.429\\
$\Delta_m/\Delta_m^{\rm twin}$, sub-horizon & 1.0137 & 1.0224\\
fifth force on $\Delta_m$ & $-0.37\%$ & $-0.014\%$\\
window, $k=3,10\,a_0H_0$ & 1.70, 0.77 & 2.39, 0.68\\
late ISW / twin & 0.96--0.97 & 0.93--0.96\\
$\max|\Delta C_\ell/C_\ell|$, $\ell\le30$ & $0.8\%$ & $0.7\%$
\end{tabular}
\end{ruledtabular}
\end{table}

Table~\ref{tab:pert} and Fig.~\ref{fig:pert} summarize the results. On sub-horizon scales the growth of the comoving matter contrast $\Delta_m$ relative to the twin is independent of $k$ and agrees with the quasi-static value, so $\sigma_8$ changes by $0.02\%$ and $f\sigma_8$ by $0.3\%$; the fifth force lowers the growth by $0.37\%$ in Model I and $0.014\%$ in Model II. Near the horizon, $k\lesssim10^{-3}\,{\rm Mpc}^{-1}$, the ratio falls towards $1.006$, the familiar horizon-scale departure from the quasi-static limit. The scalar fluctuation shows the transient growth of Sec.~\ref{sec:stability} and nothing else. The late ISW power is $3$--$7\%$ below that of the twin, because the potentials decay less, in line with the higher growth. Since the ISW effect is a minor part of the large-angle signal, the total changes by less than $1\%$, far inside cosmic variance.

We also evolve an independent scalar fluctuation, $\delta u=\delta u_0$ set at $z=10^6$, before the trap forms, with no initial curvature ($\Phi=\theta=\delta_b=\delta_r=0$) and the CDM contrast chosen so that the energy constraint~\eqref{eq:pert00} holds exactly. As the trap forms, the fluctuation oscillates and decays, to about $4\%$ (I) and $9\%$ (II) of $\delta u_0$ by $z=10^4$ and to $\sim10^{-3}$ by $z=200$. Today it induces $|\Phi|\le2\times10^{-5}\,\delta u_0$ and $|\Delta_m|\le3\times10^{-4}\,\delta u_0$ for $3\times10^{-4}\le k\le0.3\,{\rm Mpc}^{-1}$. For a field that is light during inflation, $\delta u_0\lesssim H_{\rm inf}/(2\pi\Mpl)\approx3\times10^{-6}$ for a tensor-to-scalar ratio $r<0.036$~\cite{BICEP:2021xfz}, so its contribution to the matter perturbations is at most of order $10^{-5}$ of the adiabatic one, on the largest scales, and far smaller elsewhere. The trap thus erases primordial scalar isocurvature as well.
\bibliography{references}

\end{document}